\pdfoutput=1
\documentclass[journal]{IEEEtran}
\usepackage{comment}
\usepackage{cite}
\usepackage{amsmath,amssymb,amsfonts}
\usepackage{algorithmic}
\usepackage{colortbl}
\usepackage{booktabs}
\usepackage{graphicx}
\usepackage{textcomp}
\usepackage[table]{xcolor}
\usepackage{multirow}
\usepackage{url}
\usepackage{makecell}
\usepackage{soul}
\usepackage{threeparttable}
\usepackage{float}
\usepackage{stfloats}
\usepackage{eso-pic}
\newcommand{\IEEEsharingnotice}{\textcopyright~2026 IEEE. Personal use of this material is permitted. Permission from IEEE must be obtained for all other uses, in any current or future media, including reprinting/republishing this material for advertising or promotional purposes, creating new collective works, for resale or redistribution to servers or lists, or reuse of any copyrighted component of this work in other works.}
\AddToShipoutPictureFG{\AtPageLowerLeft{\put(46,12){\parbox[b]{520pt}{\normalfont\fontsize{6}{7}\selectfont
Author Accepted Manuscript accepted for publication in \textit{IEEE Transactions on Biomedical Circuits and Systems}. DOI: \url{https://doi.org/10.1109/TBCAS.2026.3758238}.\\
\IEEEsharingnotice}}}}

\ifCLASSINFOpdf
\else

\fi

\begin{document}

\title{A Frequency-Splitting-Based Implant-Side\\
IC for Wireless Power Transfer and\\
Bidirectional Communication}

\author{Yu Huang,~\IEEEmembership{Graduate~Student~Member,~IEEE},
        Swarnava Ghosh, Eric Liu,~\IEEEmembership{Student~Member,~IEEE},
        Yongkang~Cheng,~\IEEEmembership{Student~Member,~IEEE},
        Ping-Hsuan~Hsieh,~\IEEEmembership{Member,~IEEE},
        Roman~Genov,~\IEEEmembership{Senior~Member,~IEEE},
        and~Xilin~Liu,~\IEEEmembership{Senior~Member,~IEEE}
\thanks{This work was supported in part by the Natural Sciences and Engineering Research Council of Canada (NSERC), Discovery Grant RGPIN-2022-04957, in part by the University of Toronto, and in part by the University Health Network.}

\thanks{Yu Huang, Swarnava Ghosh, Eric Liu, Yongkang Cheng, Roman Genov, and Xilin Liu are with the Edward S. Rogers Sr. Department of Electrical and Computer Engineering, University of Toronto, Toronto, ON M5S 2E4, Canada (e-mail: xilinl.liu@utoronto.ca).}
\thanks{Ping-Hsuan Hsieh is with the Department of Electrical Engineering, National Tsing Hua University, Hsinchu, 30013, Taiwan.}
}
\markboth{Author Accepted Manuscript | IEEE Transactions on Biomedical Circuits and Systems}
{Huang \MakeLowercase{\textit{et al.}}\ Frequency-Splitting-Based Dual-Eigenmode WPT and Data Communication}
\maketitle

\begin{abstract}
Battery-free neural implants increasingly adopt a shared inductive link for both wireless power transfer (WPT) and backscatter-based data communication. However, conventional designs suffer from a fundamental trade-off between power transfer efficiency (PTE) and data rate, because the high-quality-factor ($Q$) resonant links required for high PTE inherently limit the backscatter bandwidth.
This paper presents a frequency-splitting-based dual-eigenmode implant-side IC for WPT and bidirectional data communication  that mitigates the conventional trade-off between PTE and data rate by exploiting the frequency-splitting phenomenon in strongly coupled inductive links. When the coupling coefficient exceeds a critical threshold, the inductive link exhibits two distinct resonant eigenmodes. The proposed architecture utilizes the upper eigenmode for high-efficiency WPT, aligns the backscatter uplink with the lower eigenmode to achieve high gain and large carrier separation for a high-data-rate uplink, and leverages the two eigenmodes for a frequency-shift keying (FSK)-based high-speed data downlink. A prototype implemented in 65\,nm CMOS features a quadrature phase-shift keying (QPSK) backscatter transmitter and an injection-locked ring oscillator (ILRO)-based FSK receiver.
Validated \textit{ex vivo} through 6.6\,mm of porcine tissue, the prototype demonstrates a state-of-the-art 200\,Mb/s backscatter uplink at 0.67\,pJ/b with a BER below 10\textsuperscript{-5}, a 60\,Mb/s FSK downlink at 21.7\,pJ/b, and a peak 48.6\% AC–DC PTE over a 450\,MHz inductive link. These results demonstrate that frequency splitting enables simultaneous high-efficiency WPT and high-speed bidirectional communication over a shared inductive link, paving the way for next-generation battery-free neural implants at shallow depths.
\end{abstract}

\begin{IEEEkeywords}
Wireless power transfer (WPT), frequency-splitting, dual-eigenmode, backscattering, injection-locked ring oscillator, neural implants.
\end{IEEEkeywords}

\IEEEpeerreviewmaketitle

\section{Introduction}

\begin{figure}[!ht]
    \centering
    \includegraphics[width=.98\linewidth]{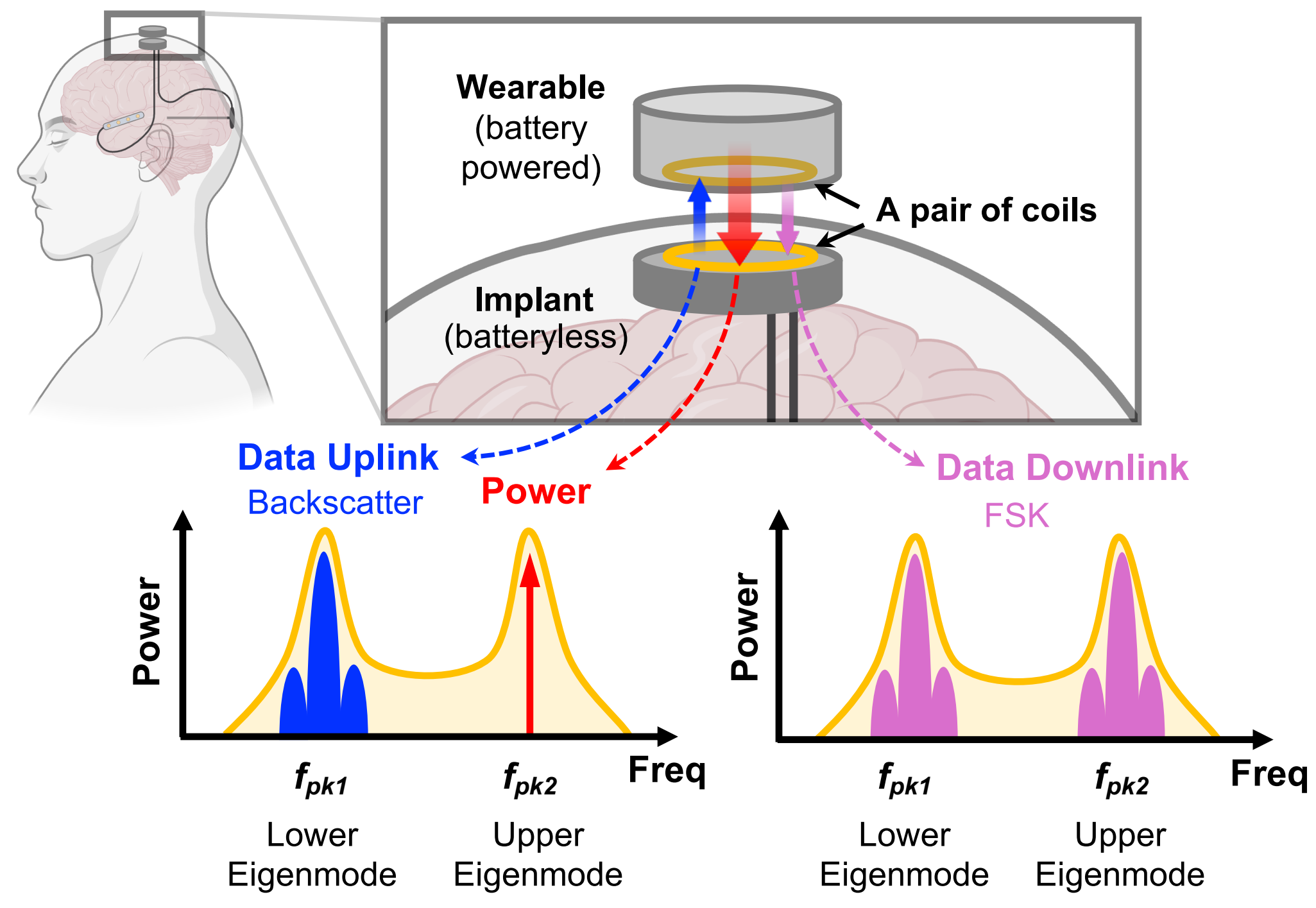}     \vspace{-3mm}
    \caption{Conceptual illustration of the proposed frequency-splitting-based dual-eigenmode WPT and bidirectional data communication system for battery-free neural implants.} \vspace{-3mm}
    \label{fig:intro}
\end{figure}

Neural implants increasingly eliminate batteries to enable safer and less invasive miniaturization, making wireless power transfer (WPT) essential for continuous operation. Among available WPT technologies, near-field inductive coupling has emerged as one of the most widely adopted solutions due to its high power transfer efficiency (PTE) at shallow implantation depths and compatibility with compact implementations~\cite{8410809, 7926319,mdpi2023}. A single inductively coupled coil pair can support both WPT and data communication (Fig.~\ref{fig:intro}), reducing implant size and system complexity.

Meanwhile, emerging brain-computer interfaces and neuroprostheses demand high-speed data uplinks (e.g., $>$100\,Mb/s) to stream high-density neural recordings~\cite{Willett2023_Nature}. Achieving high data rates under the stringent power budgets of battery-free neural implants remains challenging. While far-field ultra-wideband (UWB) links can support high throughput, severe tissue attenuation requires prohibitively large transmitter (TX) power~\cite{Minyoung1, Milin1,soltani202221}.
Alternatively, low-power TXs operating in the ISM or MedRadio bands can maintain sub-milliwatt power levels, but their achievable data rates are constrained by limited channel bandwidths~\cite{7337730, PNS}.
To address this challenge, backscatter-based telemetry combined with inductive WPT has emerged as a promising solution.
By reusing the continuous-wave WPT carrier as the communication carrier, backscatter uplinks eliminate the need for a power-hungry on-chip RF oscillator, significantly improving energy efficiency~\cite{WPTmutiple, WPTME, COOK}.

However, conventional backscatter designs suffer from a fundamental trade-off between PTE and communication bandwidth.
Maximizing PTE requires a high-quality-factor ($Q$) resonant link with a sharply peaked transfer function (TF), inherently narrowing the available modulation bandwidth. In conventional designs, the backscatter sidebands experience significant attenuation as they fall within the steep roll-off region of the resonant response. Lowering $Q$ widens the modulation bandwidth at the cost of PTE, limiting reported uplink throughput to typically below 20\,Mb/s~\cite{COOK,11409287,10897927,9906056}.

In this work, we address this long-standing limitation by exploiting a physical mechanism inherent to strongly coupled resonators, known as frequency-splitting~\cite{Niu2012}.
When the inductive coupling coefficient exceeds a critical threshold, the link splits into two high-gain resonant eigenmodes centered at $f_{pk1}$ and $f_{pk2}$.
Although prior studies have exploited frequency-splitting for downlink optimization~\cite{9365781,11229985}, its potential to simultaneously support frequency-separated power delivery and high-throughput data uplink has remained unexplored.
In this paper, we show that the backscatter uplink TF exhibits dual eigenmodes closely aligned with those of the forward WPT link. This key observation establishes that frequency splitting governs both the forward WPT and reverse backscatter channels.

Based on this principle, we introduce a dual-eigenmode WPT and bidirectional data communication architecture. The upper eigenmode is utilized for high-efficiency WPT, while the lower eigenmode is exploited as a dedicated wideband channel for a quadrature phase-shift keying (QPSK) backscatter uplink. In addition, the frequency separation between the two resonant eigenmodes is leveraged to realize a high-speed frequency-shift keying (FSK) downlink.
To validate this concept, we developed a 65\,nm ASIC integrating a QPSK backscatter uplink TX, an injection-locked ring oscillator (ILRO)-based FSK downlink RX, a tunable resonant network, and a power rectifier. A nominal resonant frequency of 450\,MHz provides wider per-eigenmode bandwidth, proportional to $f_0/Q$, and greater separation between the power and data eigenmodes, supporting the target uplink rate. Under the measured coupling, the link splits into a 390\,MHz lower eigenmode for the backscatter uplink and a 510\,MHz upper eigenmode for WPT. \emph{Ex vivo} measurements through 6.6\,mm of porcine tissue validate the formation of two eigenmodes and demonstrate a 200\,Mb/s uplink, a 60\,Mb/s downlink, and a peak 48.6\% AC--DC WPT efficiency over the 450\,MHz link.

This work was first presented at the International Solid-State Circuits Conference (ISSCC)~\cite{10904677}. Compared to the conference version, this paper expands the theoretical analysis through a derivation of the backscatter transfer function and an analysis of load-dependent frequency splitting. It also provides detailed circuit implementations and design trade-offs for the rectifier, tunable resonant network, uplink transmitter, and downlink receiver. The expanded experimental characterization includes WPT efficiency, uplink data rate and eigenmode separation versus coil distance, and BER versus LO detuning, clarifying the demonstrated operating range and sensitivity to frequency mismatch.

The remainder of this paper is organized as follows. Section II presents the theoretical analysis and modeling of the proposed dual-eigenmode framework. Section III describes the circuit implementation of the transceiver architecture. Section IV presents the experimental results and discussion. Finally, Section V concludes the paper.

\section{Theoretical Analysis and Modeling}

\subsection{Limitations of Conventional Backscatter Links}

\begin{figure}[!b]
    \centering
    \includegraphics[width=\linewidth]{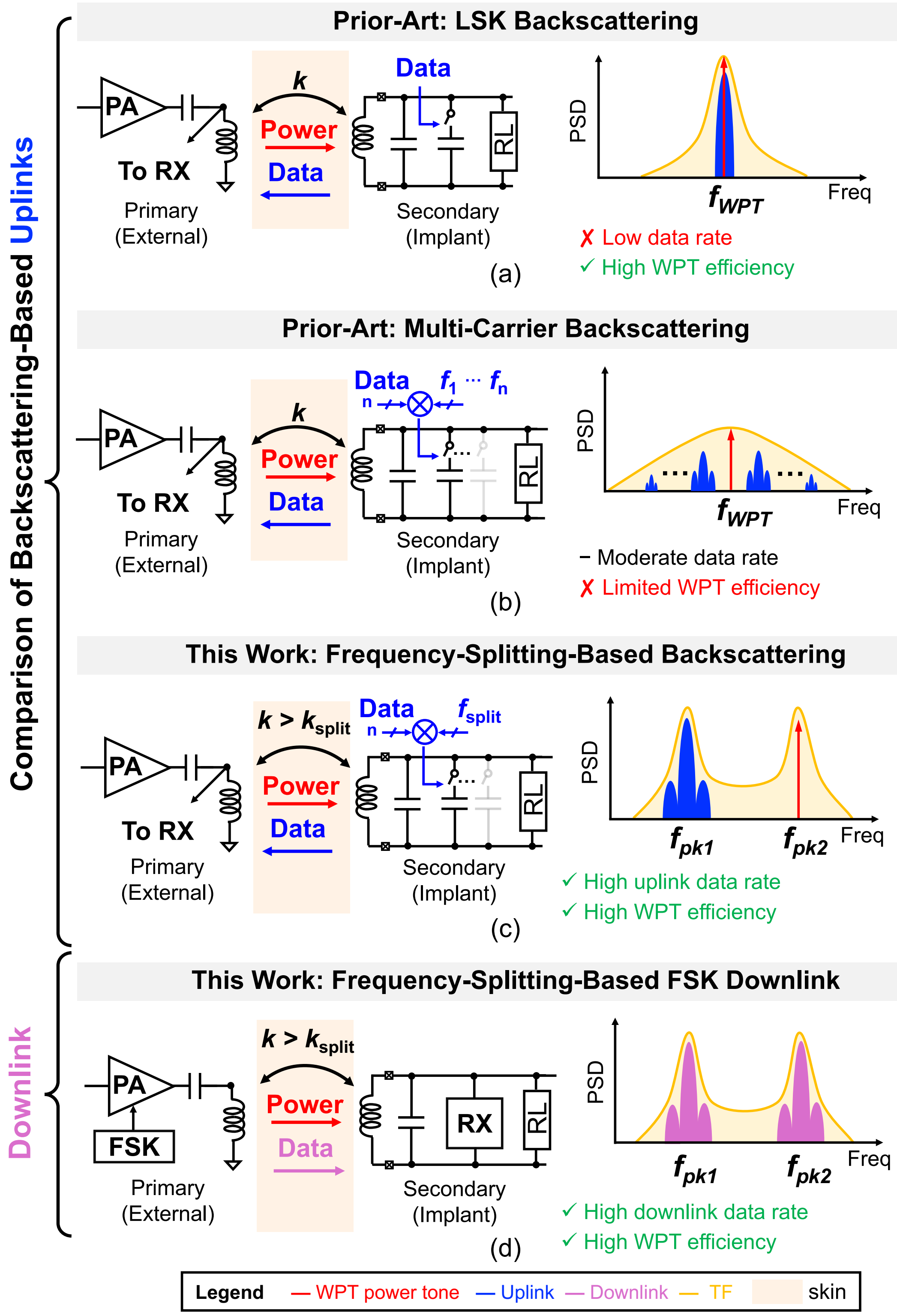}
    \caption{Comparison of conventional backscatter-based uplink designs (a, b) with the proposed frequency-splitting-based approach for both uplink (c) and downlink (d).}
    \label{fig:comp}
\end{figure}

Conventional approaches for integrating backscatter data links into inductive WPT systems can be broadly categorized into two main strategies, as illustrated in Fig.~\ref{fig:comp}.
First, load-shift keying (LSK) is a widely adopted modulation scheme (Fig.~\ref{fig:comp}(a)), where perturbing the secondary-side impedance induces detectable voltage variations at the primary side. However, the sharply peaked WPT TF possesses an effective bandwidth proportional to $\sqrt{2} {f_{carrier}}/{Q}$~\cite{bowick1982rf}. As a result, the high $Q$ required for high PTE constrains the backscattered bandwidth, limiting conventional LSK data rates to 100\,kb/s--10\,Mb/s~\cite{10416348,4667645}. Advanced LSK-based techniques, such as cyclic ON–OFF keying (COOK)~\cite{COOK}, mitigate this limitation by synchronizing the switching operation with the resonator zero-voltage crossings to accelerate resonance recovery. While COOK has demonstrated data rates up to 6.78\,Mb/s over a 13.56\,MHz carrier, scaling the architecture toward higher frequencies requires highly accurate and thus power-hungry timing control circuits.

Second, a recent approach enhances the backscatter data rate by up-converting the baseband data onto multiple subcarrier frequencies prior to load modulation (Fig.~\ref{fig:comp}(b))~\cite{WPTmutiple}. By shifting the data spectrum away from the WPT carrier, this approach supports higher-order modulation schemes, such as phase-shift keying (PSK). Distributing the backscattered signal across multiple frequency carriers further improves the aggregate data rate, with up to 20.16\,Mb/s demonstrated over a 403.2\,MHz WPT link~\cite{WPTmutiple}. However, frequency components farther from the WPT carrier experience progressively larger attenuation, thereby degrading the achievable link SNR and limiting the maximum data rate. Although intentionally lowering the $Q$ can flatten the TF, it unavoidably degrades the PTE, leaving the fundamental bandwidth-efficiency trade-off unresolved.

\subsection{Proposed Dual-Eigenmode Architecture}

We propose a backscattering scheme that exploits the frequency-splitting phenomenon inherent in strongly coupled inductive links, as shown in Fig.~\ref{fig:comp}(c).
When the coupling coefficient exceeds a critical threshold (derived later in Section II-C), the link TF splits into two distinct resonant eigenmodes. By assigning the up-converted backscatter data spectrum to the lower eigenmode ($f_{pk1}$) and aligning the high-power WPT carrier to the upper eigenmode ($f_{pk2}$), the proposed system provides each channel with its own high-gain resonant peak. The key advantage lies in where the data spectrum is placed. In a single-resonance link, the sole resonant peak is occupied by the WPT carrier. Although up-converting the data to a subcarrier offset avoids direct interference with the carrier, the sidebands then fall on the roll-off skirt of the TF, where the attenuation grows with the offset frequency. As a result, spectral separation from the WPT tone and sideband transfer gain become conflicting requirements.
The frequency-splitting link relaxes this conflict by providing a dedicated second resonant peak: the data sideband centered at $f_{pk1}$ benefits from resonant enhancement while being separated from the WPT tone at $f_{pk2}$ by $f_{pk2}-f_{pk1}$ (120\,MHz in this design). Although wideband data still undergo channel attenuation and distortion, the second peak provides substantially higher gain around the sideband center than a single-resonance link. This separation also simplifies external RX filtering by enabling frequency-selective suppression of the WPT tone before QPSK demodulation, reducing reliance on dedicated carrier-cancellation circuitry. Together, these properties enable an ultra-high-data-rate uplink while avoiding the large PTE reduction associated with intentionally lowering the link Q. Furthermore, this dual-peak TF naturally facilitates a high-speed data downlink using FSK, as illustrated in Fig.~\ref{fig:comp}(d). The large frequency separation between the two eigenmodes significantly improves the downlink demodulation margin while retaining a high PTE.
Although frequency splitting does not eliminate the \(Q\)-dependent bandwidth of each eigenmode, the additional resonant peak and increased frequency separation enable more favorable power–data allocation, improving the system-level balance between WPT efficiency and data rate relative to a conventional single-resonance link.

It is important to emphasize that the transfer behavior governing the backscatter uplink differs from the forward WPT response. The forward link describes power delivery from the external coil to the implant load, whereas the backscatter uplink describes how a secondary-side impedance perturbation is translated into a voltage variation at the external coil. Prior frequency-splitting implant studies have exploited the split eigenmodes only for the forward path; whether the reverse backscatter path exhibits a comparable dual-eigenmode structure has remained unexamined. A central finding of this work is that the backscatter uplink TF also exhibits two eigenmodes, whose peak locations closely coincide with those of the forward WPT TF. This property yields a practical frequency-planning principle: when the WPT carrier is placed at the upper eigenmode for maximum WPT gain, the uplink signal is maximized by aligning the modulation sideband with the lower eigenmode, and although the backscatter TF is not directly observable in a shared-coil link, the optimal sideband location can be determined from the readily measured forward response and the on-chip oscillator tuned accordingly. The analytical characterization of both responses is detailed in the remainder of this section.

\subsection{Modeling of Frequency-Splitting Link}

\begin{figure}[!b]
    \centering \vspace{-2mm}
    \includegraphics[width=.7\linewidth]{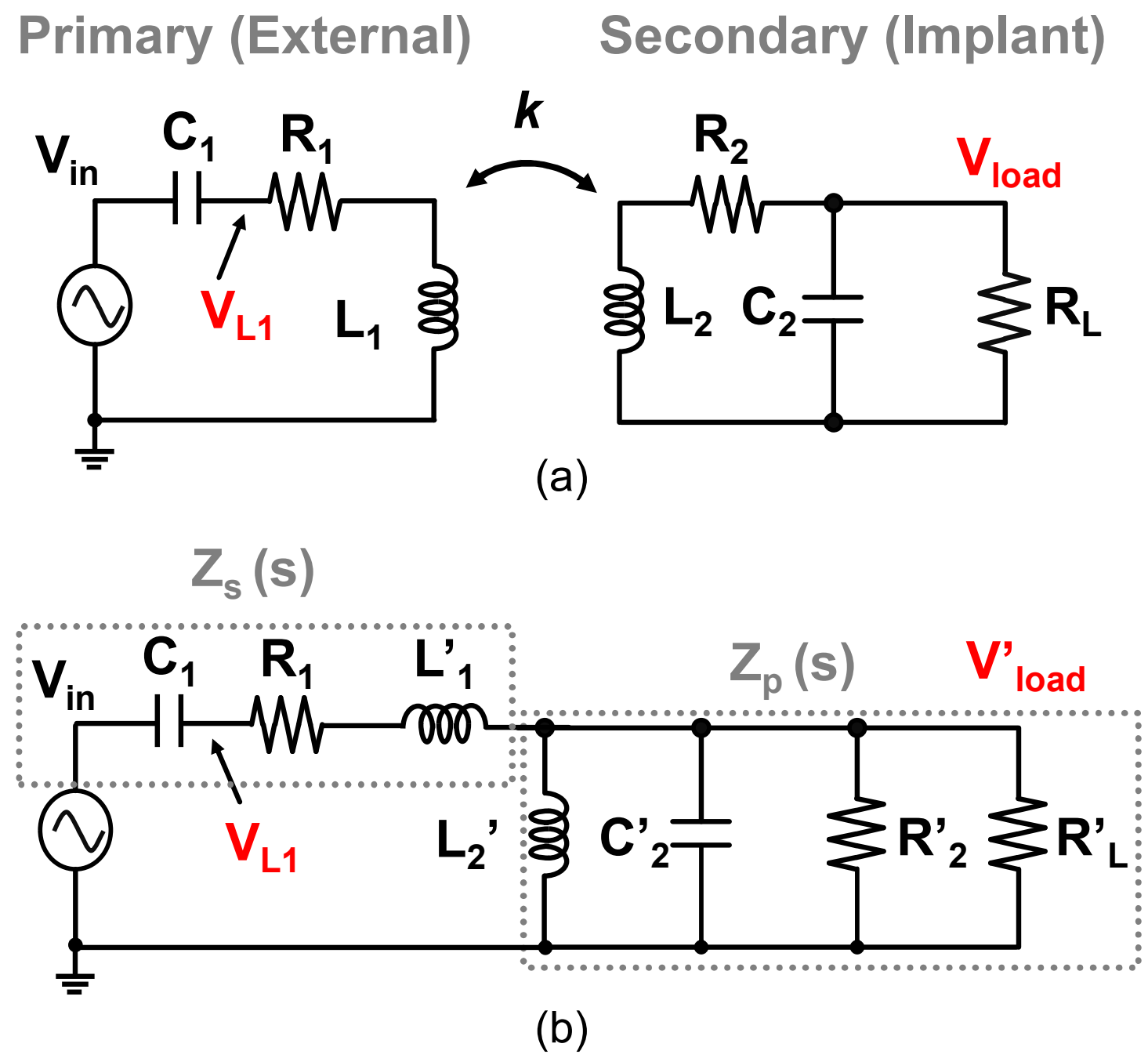}\vspace{-2mm}
    \caption{ (a) Simplified model of inductive coupling-based WPT systems. (b) Equivalent model with secondary-side components transferred to the primary side.}
    \label{fig:model_sch_part1}
\end{figure}

The inductive link for WPT and data communication can be modeled as a pair of coupled resonant tanks, consisting of a primary and a secondary resonator, as shown in Fig.~\ref{fig:model_sch_part1}(a). The primary side comprises an inductor $L_1$ with series resistance $R_1$ and a series resonating capacitor $C_1$, while the secondary side consists of an inductor $L_2$ with series resistance $R_2$, a resonating capacitor $C_2$, and an equivalent load resistance $R_L$. The two inductors are coupled through a mutual inductance $M = k\sqrt{L_1 L_2}$, where $k$ is the coupling coefficient.

\begin{figure*}[!b]
    \centering
    \includegraphics[width=.68\linewidth]{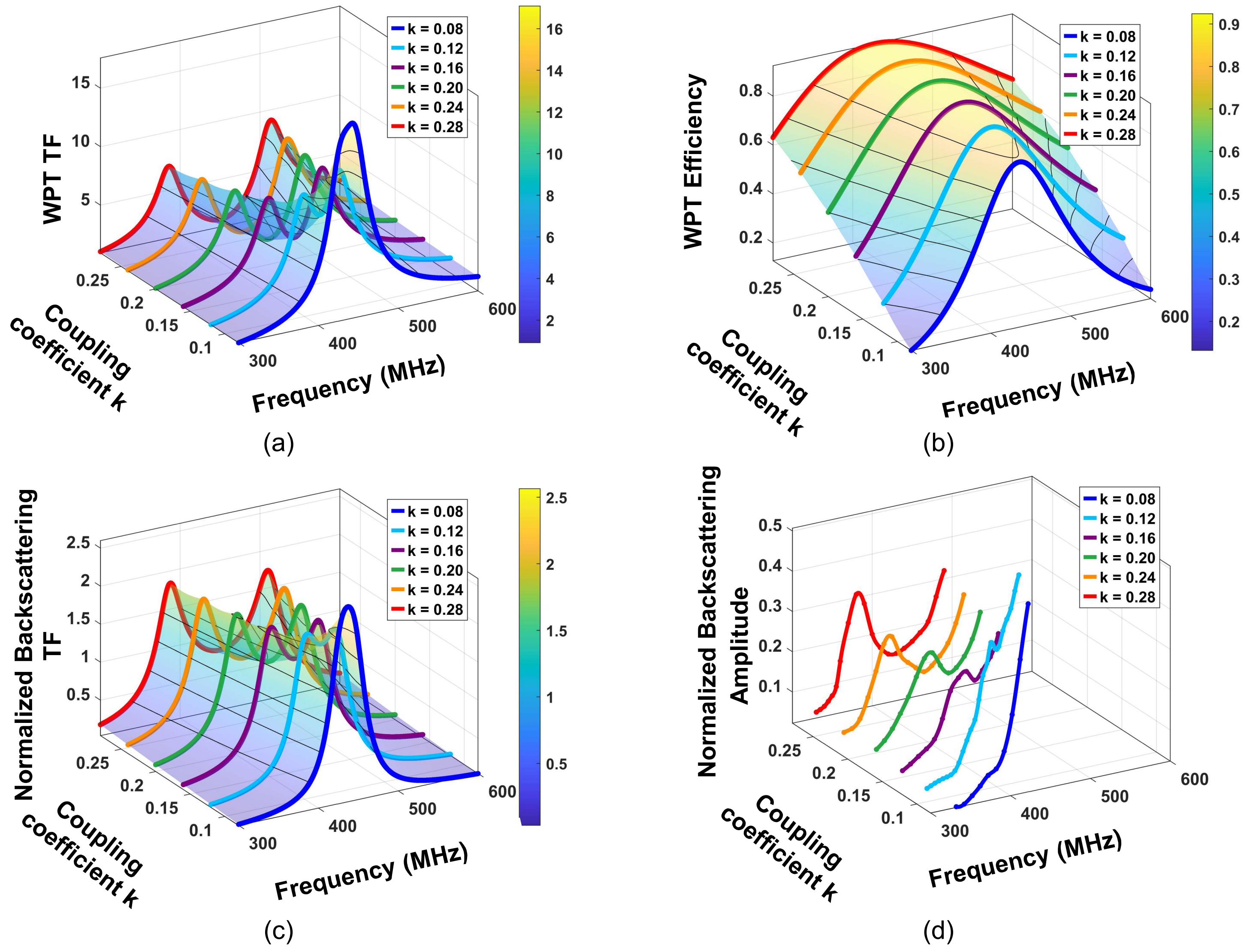} \vspace{-2mm}
    \caption{Circuit-level simulations (Keysight ADS) of the inductive WPT link and uplink backscatter response. (a) WPT TF, $V_{load}/V_{in}$ in AC simulation. (b) PTE, $P_{load}/P_{in}$ in AC simulation, where $P_{in}$ is the AC power injected into the external resonator and $P_{load}$ is the AC power received at the implant load. (c) Uplink backscattering TF in AC simulation. (d) Backscattered tone amplitude obtained from transient simulations at the external coil as the switching frequency $f_{sw}$ is swept.}     \label{fig:model_sims}
\end{figure*}

\begin{table}[!h]
\renewcommand{\arraystretch}{1.4} \vspace{-3mm}
\caption{Component Transformations}
\label{tab:reflected_components}
\centering
\begin{tabular}{cc}
\toprule
\textbf{Component} & \textbf{Transformed Expression} \\
\midrule
$L_1'$ & $L_1 \cdot (1 - k^2)$ \\
$L_2'$ & $k^2 \cdot L_2$ \\
$R_2'$ & $k^2 \cdot Q_{L}^{2} \cdot R_2$ \\
$R_L'$ & $R_L \cdot k^2$ \\
$C_2'$ & $C_2 \cdot \frac{1}{k^2}$ \\
$C_{sw}'$ & $C_{sw} \cdot \frac{1}{k^2}$ \\
\bottomrule
\end{tabular}
\end{table}

Both resonators are designed to share the same natural resonant angular frequency $\omega_0 = 1/{\sqrt{L_1 C_1}} = 1/{\sqrt{L_2 C_2}}$~\cite{van2009inductive}. The voltage TF $H_{\textit{WPT}}(s)$ from the primary excitation voltage $V_{in}$ to the secondary load voltage $V_{load}$ can be derived  by converting the secondary components to the primary side~\cite{9833309}, as shown in Fig.~\ref{fig:model_sch_part1}(b). The reflected component parameters are listed in Table~\ref{tab:reflected_components}, where $Q_L = \omega_0 L_2 / R_2 $ denotes the unloaded quality factor of $L_2$.

With the impedance $Z_p$ formed by $L_2' \mathbin{\parallel} C_2' \mathbin{\parallel} R_2' \mathbin{\parallel} R_L'$, and the series impedance $Z_s(s)$ formed by $1/{sC_1} + R_1 + sL_1'$, the WPT TF $H_{\textit{WPT}}(s)$ is given by
\begin{equation}
H_{\textit{WPT}}(s)=\frac{V_{load}'(s)}{V_{in}(s)} =  \frac{Z_p(s)}{Z_s(s)+ Z_p(s)}\text{,}
\label{equ:VLOAD}
\end{equation}
where $V_{load}'(s)$ is the transformed load voltage that, together with $R_L'$, preserves the active power of the physical load. The optimal operating frequency that maximizes the WPT link gain can then be determined by solving
\begin{equation}
    \frac{\partial H_{\textit{WPT}}(s)}{\partial \omega} = 0.
\label{equ:de}
\end{equation}

When $k$ exceeds a splitting threshold $k_{split}$,
Eq.~\eqref{equ:de} yields
two solutions corresponding to local maxima
of the WPT voltage gain~\cite{Niu2012}.
As a result, $H_{\textit{WPT}}(s)$ exhibits a
frequency-splitting response with
two resonant peaks.
Although the resonators share the same natural
frequency, the implant load produces unequal loaded quality
factors. A first-order expansion near resonance gives the
approximate splitting condition
\begin{equation}
    k > k_{split} \approx
    \sqrt{
        \frac{1}{2Q_{pri}^2}
        + \frac{1}{2Q_{sec}^2}
    }\text{,}
\end{equation}
where the loaded quality factors are
\begin{equation}
    Q_{pri}=\frac{\omega_0L_1}{R_1},
    \qquad
    Q_{sec}=
    \frac{\omega_0L_2R_L}
    {R_2R_L+(\omega_0L_2)^2}\text{.}
\end{equation}

For the load-dominated secondary resonator
considered here, $Q_{pri}\gg Q_{sec}$, and the approximate
threshold simplifies to
\begin{equation}
    k_{split}\approx\frac{1}{\sqrt{2}Q_{sec}}
    =\frac{1}{\sqrt{2}}
    \left(
        \frac{R_2}{\omega_0L_2}
        +\frac{\omega_0L_2}{R_L}
    \right)\text{.}
    \label{equ:ksplit}
\end{equation}

Thus, reducing $R_L$  raises the coupling required for splitting.
These expressions provide a near-resonance estimate, while
quantitative thresholds are obtained from the full transfer
function in Eq.~\eqref{equ:VLOAD}.

When $k > k_{split}$, the two resonant peak frequencies are approximately
\begin{equation}
\omega_{pk1,pk2} \approx \frac{\omega_0}{\sqrt{1 \pm k}}\text{,}
\label{equ:w}
\end{equation}
where $\omega_{pk1}$ and $\omega_{pk2}$ correspond to the lower and upper resonant peaks, respectively. The actual peak frequencies depend on loading and are determined from the full transfer function.

The frequency-splitting of $H_{\textit{WPT}}(s)$ in Eq.~\eqref{equ:VLOAD} is evaluated using Keysight ADS simulations. The inductive link is designed with a natural resonant frequency of $f_0=450\,\mathrm{MHz}$, corresponding to $\omega_0=2\pi f_0$. The primary and secondary resonators are modeled symmetrically with $L_1 = L_2 = 89\,\mathrm{nH}$ and $C_1 = C_2 = 1.4\,\mathrm{pF}$. Parasitic losses are modeled using series resistances $R_1 = R_2 = 2\,\Omega$, while the equivalent load resistance $R_L$ is set to $2\mathrm{k}\Omega$.

The simulated link characteristics are plotted in Fig.~\ref{fig:model_sims}. It can be seen that as $k$ increases beyond the threshold (between 0.08 and 0.12), the system enters the strong-coupling regime $\bigl(k>k_{split}\bigr)$. The forward WPT TF of $V_{load}/V_{in}$ in Fig.~\ref{fig:model_sims}(a) exhibits the expected dual-eigenmode behavior with two resonant peaks at $f_{pk1}$ and $f_{pk2}$, consistent with the theoretical analysis.

The PTE $\eta$ is defined as the ratio of the power delivered to the load to the input power:
\begin{equation}
\eta = \frac{P_{load}}{P_{in}}
= \frac{|V_{load}|^2 / R_L}{\Re\{V_{in} I_{in}^*\}}\text{.}
\end{equation}

The simulated $\eta$ is plotted in Fig.~\ref{fig:model_sims}(b). In the frequency-splitting regime, the PTE exhibits a relatively flat plateau near the two eigenmode resonance frequencies.

\begin{figure}[!t]
    \centering
    \includegraphics[width=0.8\linewidth]{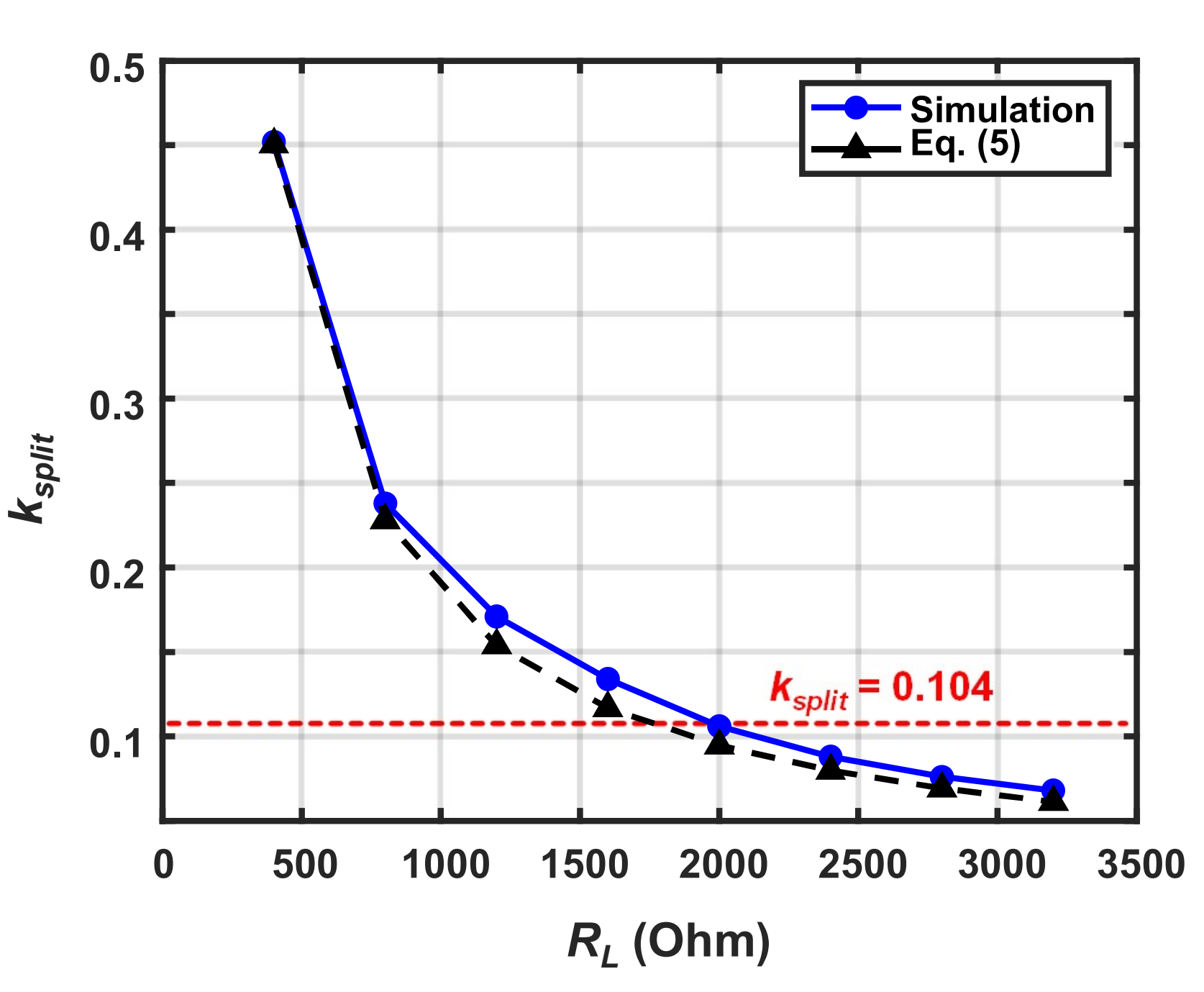} \vspace{-3mm}
    \caption{Simulated frequency-splitting threshold $k_{split}$ versus load resistance $R_L$ in ADS (blue) and approximation using Eq.~\eqref{equ:ksplit} (black).}
    \label{fig:kvsrl}
\end{figure}

Fig.~\ref{fig:kvsrl} shows the ADS-simulated splitting threshold $k_{split}$ as a function of the equivalent WPT load resistance $R_L$. At $R_L=2\,\mathrm{k}\Omega$, $k_{split}\approx0.104$, consistent with Fig.~\ref{fig:model_sims}(a), where splitting is absent at $k=0.08$ and appears at $k=0.12$. The approximation in Eq.~\eqref{equ:ksplit} agrees closely with the simulation results. Increasing $R_L$ lowers the splitting threshold, enabling operation at weaker coupling.

\subsection{Uplink Model: Backscattering in Non-Steady-State Regime}

Although the backscatter TF differs from and cannot be inferred from the forward WPT TF directly, we show that it exhibits dual eigenmodes closely aligned with those of the forward link.

\begin{figure}[!b]
    \centering \vspace{-2mm}
    \includegraphics[width=.78\linewidth]{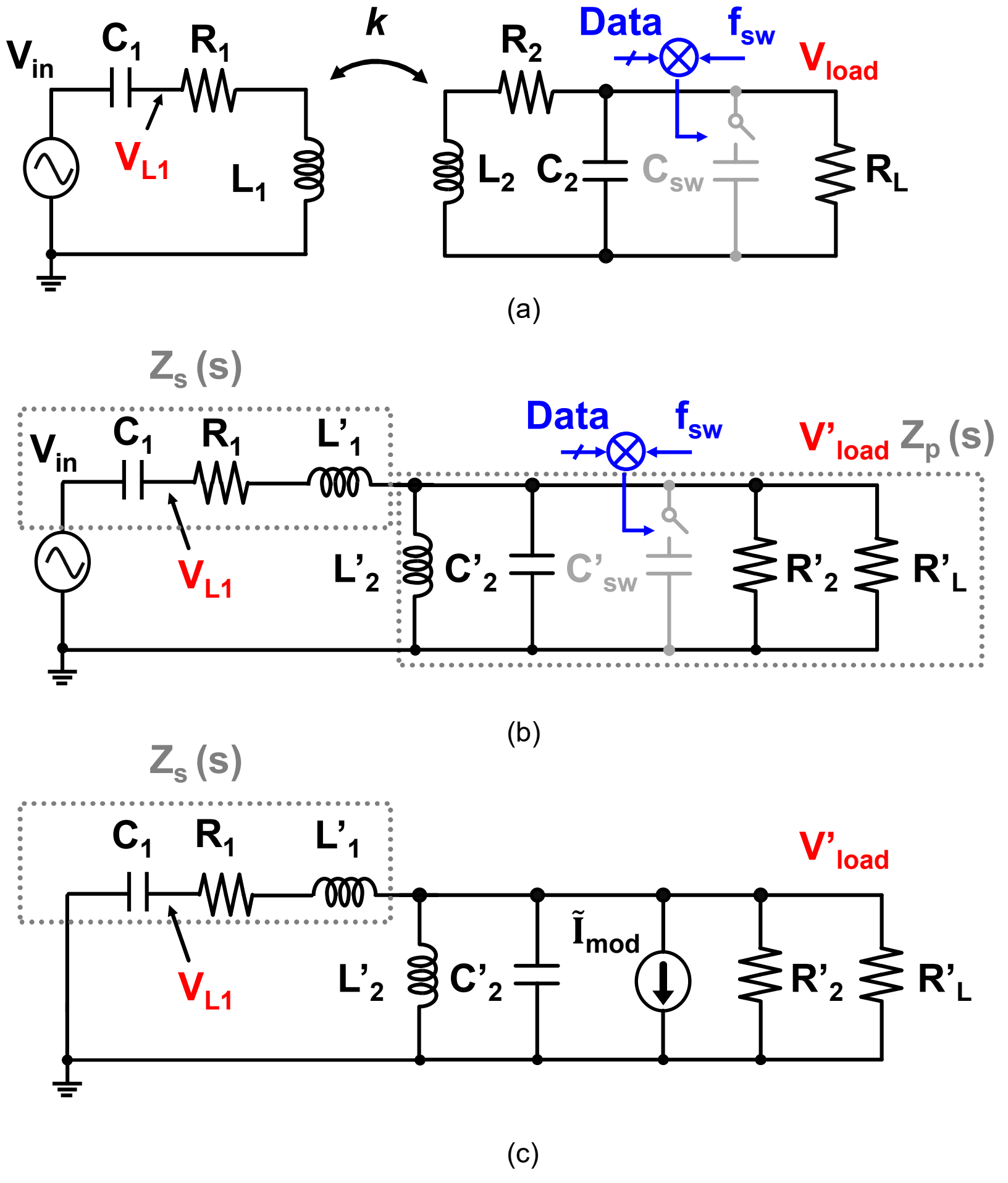}\vspace{-2mm}
    \caption{(a) Backscatter model for the inductive WPT. (b) Equivalent model at the primary side. (c) Equivalent model for the backscatter TF. }
    \label{fig:model_sch_part2}
\end{figure}

Fig.~\ref{fig:model_sch_part2}(a) shows the proposed backscatter uplink model. The baseband data are first mixed with a switching signal at $f_{sw}$, which controls the switching of $C_{sw}$ to modulate the secondary-side load impedance.
This impedance modulation produces voltage variations in $|V_{L1}|$ that can be detected and demodulated by the primary-side RX. Unlike conventional approaches that directly toggle the switch using baseband data~\cite{376158,8463542}, the proposed use of an up-converted switching signal at $f_{sw}$ enables higher-order modulation schemes such as PSK in the uplink, improving the achievable data rate \cite{7175077}.

In the equivalent model shown in Fig.~\ref{fig:model_sch_part2}(b), the reflected capacitor $C'_{sw}$ is periodically switched on and off at frequency $f_{sw}$ during backscattering, thereby modulating the effective parallel capacitance of the tank. As a result, the capacitance at node $V_{load}'$ becomes time-varying and can be expressed as
\begin{equation}
C(t) = C'_2 + S(t) C'_{sw}\text{,}
\end{equation}
where $C'_2$ is the static resonance capacitor and $S(t) \in \{0,1\}$ is a binary switching waveform representing the modulation.

The voltage across $Z_p$ can then be decomposed as
\begin{equation}
V_C(t) = V_{load}'(t) = V_{\textit{WPT}}(t) + \tilde{v}(t)\text{,}
\end{equation}
where $V_{\textit{WPT}}(t)$ is the dominant sinusoidal voltage induced by the WPT carrier, and $\tilde{v}(t)$ is a small high-frequency perturbation introduced by the switching operation.

The total current through the time-varying capacitor is governed by charge conservation:
\begin{equation}
\begin{split}
i(t) &= \frac{dQ(t)}{dt} = \frac{d\left[C(t) V_C(t)\right]}{dt} \\
     &= C(t)\frac{dV_C(t)}{dt} + V_C(t)\frac{dC(t)}{dt}\text{.}
\end{split}
\end{equation}
The first term represents the capacitor current under instantaneous capacitance $C(t)$, while the second term captures the charge-redistribution current arising from the time variation of $C(t)$ at the switching transitions of $C_{sw}$. Substituting the equations for $C(t)$ and $V_C(t)$ gives the capacitor charge as
\begin{equation}
Q(t) = \left[C'_2 + S(t)C'_{sw}\right]\left[V_{\textit{WPT}}(t) + \tilde{v}(t)\right]\text{.}
\label{equ:Qt}
\end{equation}
The unmodulated charge component $C'_2V_{\mathrm{WPT}}(t)$ is not data-bearing and is absorbed into the unmodulated WPT response. With $C'_{\mathrm{sw}}$ small relative to $C'_2$ and assuming $\tilde{v}(t)\ll V_{\mathrm{WPT}}(t)$, the cross term $C'_{\mathrm{sw}}S(t)\tilde{v}(t)$ is neglected in a first-order approximation. The term $C'_2\tilde{v}(t)$ describes the fixed capacitor's response to modulation and is retained in the linear tank. The first-order modulation excitation arises from $C'_{\mathrm{sw}}S(t)V_{\mathrm{WPT}}(t)$, where the switching waveform $S(t)$ mixes the WPT carrier to generate sidebands. Differentiating this charge term gives the equivalent injected modulation current:
\begin{equation}
i_{mod}(t) \approx \frac{d}{dt}\left[C'_{sw}\,S(t)\,V_{\textit{WPT}}(t)\right]\text{.}
\label{equ:imod}
\end{equation}
Assuming a sinusoidal WPT excitation of $A \sin(2\pi f_{in} t)$, where $f_{in} = f_{pk2}$ is chosen as the upper resonant eigenmode frequency, the product $S(t) V_{\textit{WPT}}(t)$ generates spectral components at $f_{pk2}$ and at $f_{pk2} \pm n f_{sw}$ for odd $n$, owing to the Fourier expansion of the square-wave switching waveform $S(t)$. The time derivative operator in Eq.~\eqref{equ:imod} preserves these spectral locations and scales each component by $j\omega$. Consequently, $i_{mod}(t)$ generates modulation sidebands at
\begin{equation}
f = f_{pk2} \pm f_{sw},\;
f_{pk2} \pm 3f_{sw}, \ldots
\label{equ:sideband}
\end{equation}

To quantify how these modulation current components are converted into observable voltages at the primary side, the equivalent model in Fig.~\ref{fig:model_sch_part2}(c) is employed, where the switched capacitor is represented as an injected modulation current source. The resulting backscatter TF is
\begin{equation}
\begin{split}
H_{BS}(s) &= \frac{V_{L1}(s)}{I_{mod}(s)} \\
&= \frac{1}{sC_1} \cdot \frac{Z_p(s)}{Z_s(s) + Z_p(s)} \\
&= \frac{1}{sC_1} \cdot H_{\textit{WPT}}(s)\text{.}
\end{split}
\label{equ:VL1}
\end{equation}

Similar to the forward WPT TF $H_{\textit{WPT}}(s)$, the backscatter TF $H_{BS}(s)$ also exhibits dual-eigenmode behavior when the coupling coefficient satisfies $k > k_{split}$.
As shown in Fig.~\ref{fig:model_sims}(c), two resonance peaks emerge at $f'_{pk1}$ and $f'_{pk2}$.
This similarity arises from the fact that the governing equation of frequency-splitting in~\eqref{equ:VL1} is structurally analogous to that in~\eqref{equ:VLOAD}, while the frequency-dependent impedance of $1/sC_1$ shapes the TF and shifts the peak locations slightly.

\begin{figure}[!b]
    \centering \vspace{-5mm}
    \includegraphics[width=0.65\linewidth]{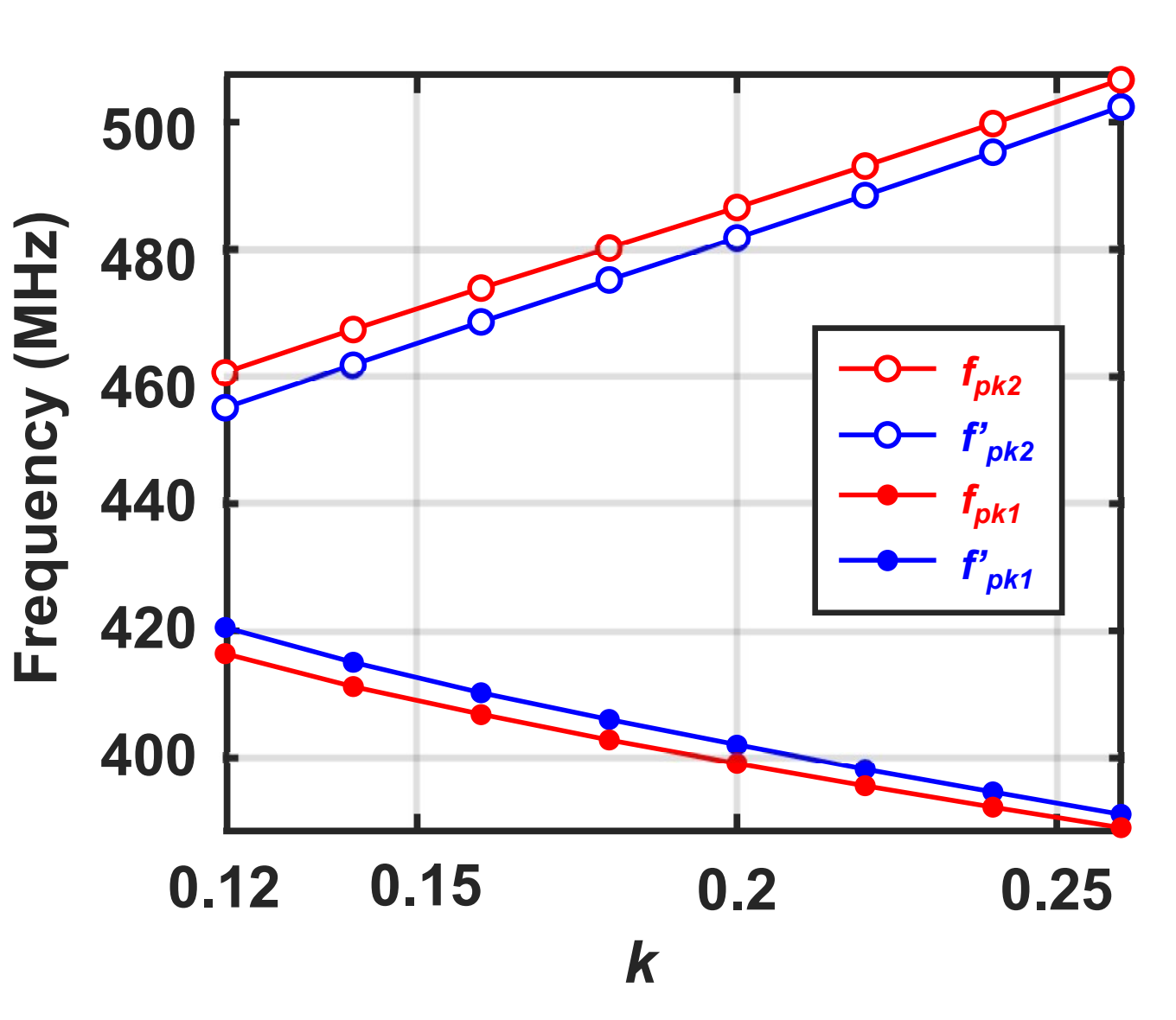}\vspace{-3mm}
    \caption{Simulated eigenmode frequencies of the forward WPT TF $H_{\textit{WPT}}(s)$ ($f_{pk1}$ and $f_{pk2}$) and the backscatter TF $H_{BS}(s)$ ($f'_{pk1}$ and $f'_{pk2}$) versus the coupling coefficient $k$.}     \label{fig:fpk}
\end{figure}

Importantly, the eigenmode frequencies of $H_{BS}(s)$ remain closely aligned with those of $H_{\textit{WPT}}(s)$. This alignment is verified in Fig.~\ref{fig:fpk}, which plots the eigenmode frequencies of both TFs as a function of $k$. While temperature-dependent component variations affect both responses through the shared coupled resonators, the frequency alignment may still be altered. In this work, this is addressed with an adjustable switching frequency through a programmable capacitor bank and VCO bias.
The frequency offset remains within a few MHz over the relevant range of $k$ and is negligible relative to the separation between the two eigenmodes.
\begin{figure*}[!t]
    \centering
    \includegraphics[width=0.75\linewidth]{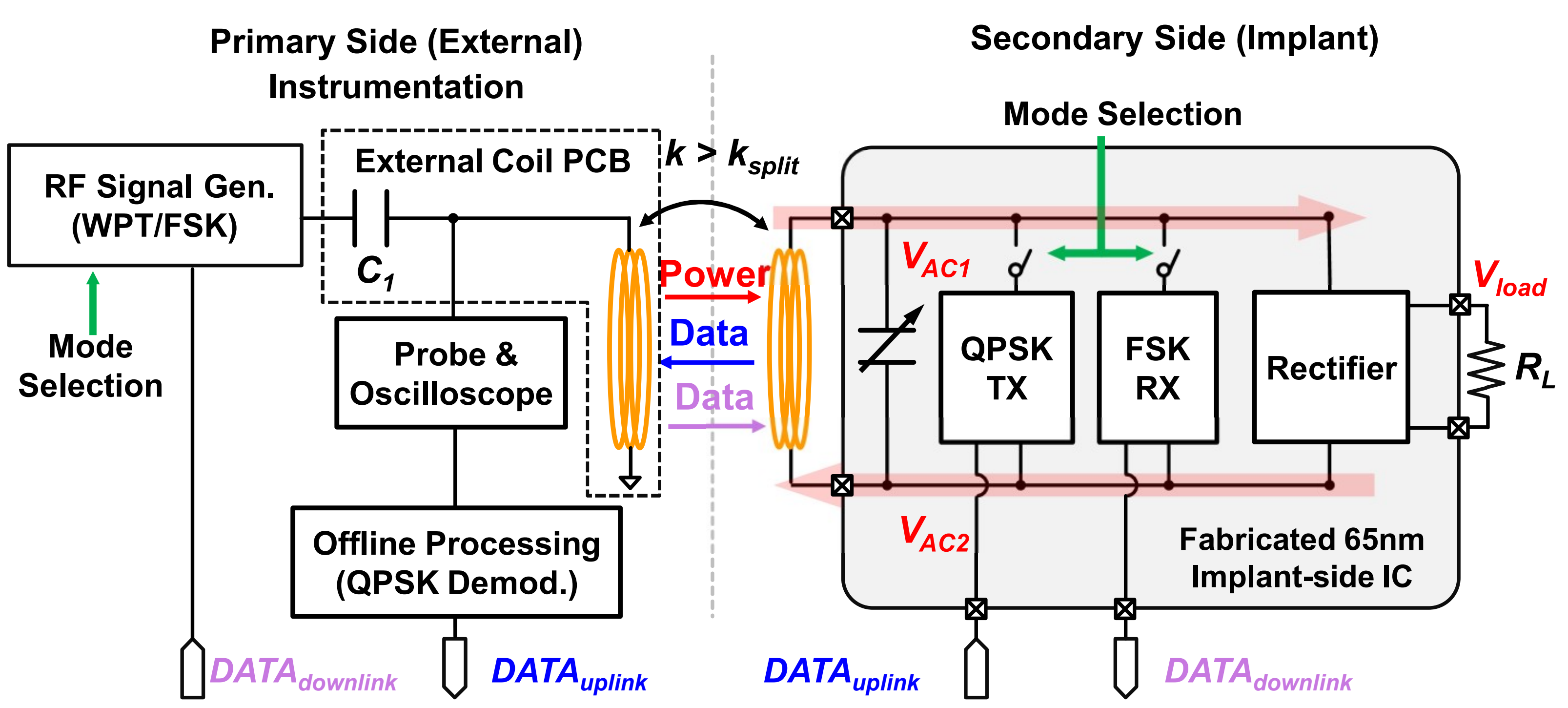}
    \caption{High-level block diagram of the proposed frequency-splitting-based WPT and bidirectional communication system, including the implant IC and external interface.}
    \label{fig:sys_diagram}
\end{figure*}

\begin{figure*}[!b]
    \centering
    \includegraphics[width=.7\linewidth]{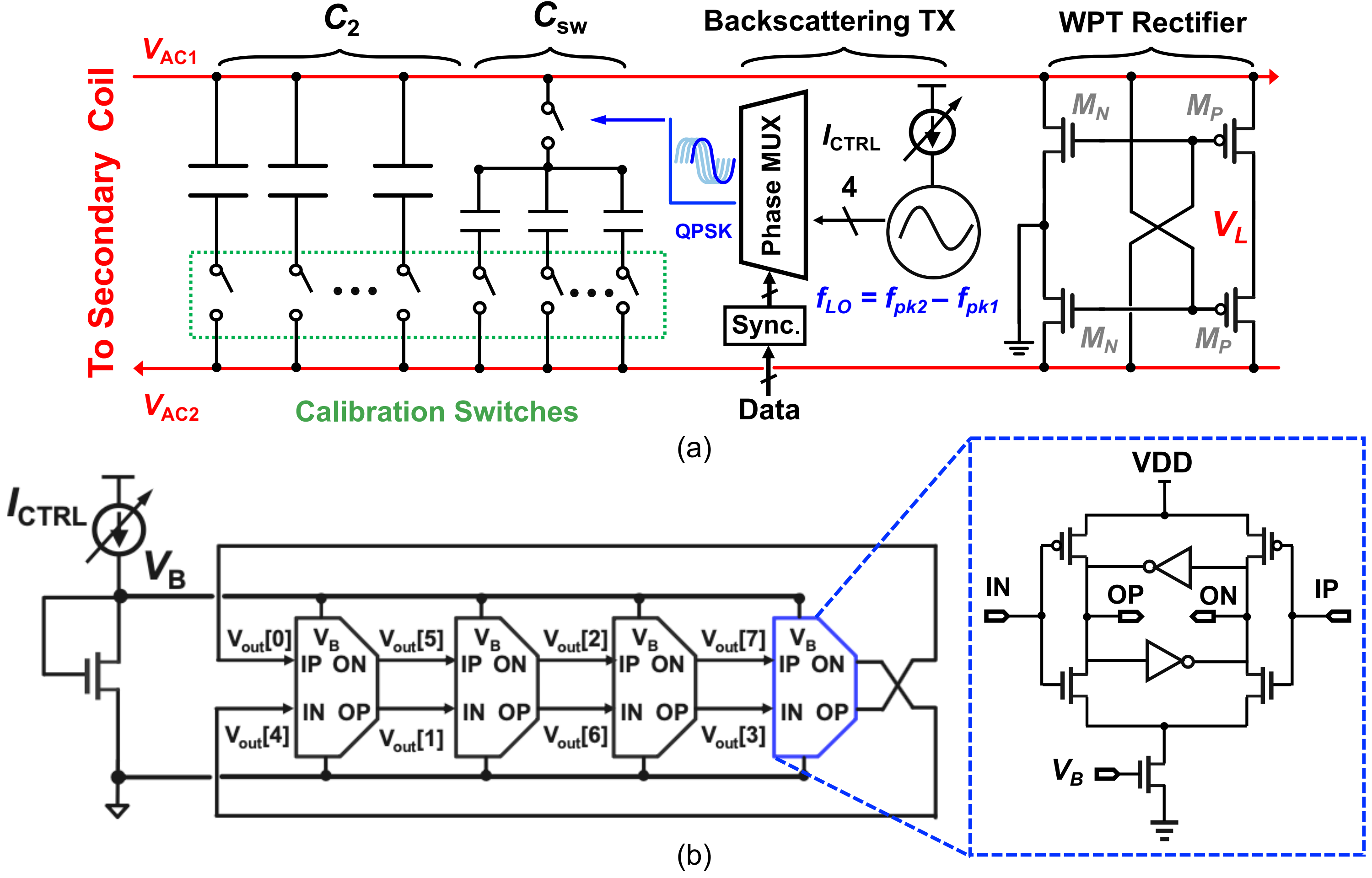}
    \caption{(a) Simplified schematic of the implant-side TX circuits, including the capacitor bank, the QPSK backscatter modulator, and the power rectifier. (b) Schematic of the VCO and differential delay cell used in the proposed IC.}
    \label{fig:tx}
\end{figure*}

The backscatter current components excite the system and are filtered by $H_{BS}(s)$. With the WPT carrier placed at $f_{in} = f_{pk2}$, the proposed design exploits the dual resonance peaks of $H_{BS}(s)$ at $f'_{pk1} \approx f_{pk1}$ and $f'_{pk2} \approx f_{pk2}$ to maximize the backscattered signal strength by aligning one of the modulation sidebands with the other eigenmode resonance. Since $H_{BS}(s)$ is not directly observable in practice, this operating condition is determined based on the forward-link response. The small peak offset introduces only a negligible reduction in backscatter gain. The condition is achieved when:
\begin{equation}
f_{sw} = f_{pk2} - f_{pk1}\text{.}
\end{equation}
Under this condition, the lower modulation sideband identified in Eq.~\eqref{equ:sideband} is aligned with the lower resonant eigenmode, maximizing the gain at its center under a narrowband approximation. Although wideband modulation experiences attenuation and distortion away from the resonant peak, eigenmode alignment enhances sideband gain relative to off-peak placement, while RX equalization can further reduce channel-induced ISI to support wideband communication.

To confirm that the peak backscattering gain frequencies are consistent with $f_{pk1}$ and $f_{pk2}$, a transient simulation was performed in Keysight ADS using the circuit model shown in Fig.~\ref{fig:model_sch_part2}(a). Fig.~\ref{fig:model_sims}(c) shows the response predicted by the first-order transfer function, whereas Fig.~\ref{fig:model_sims}(d) is obtained from transient simulations that explicitly include periodic switching of $C_{sw}$. In the transient simulation, the amplitude of the backscattering tone was plotted while sweeping the switching frequency $f_{sw}$ with the data input fixed at logic `1'. For each coupling coefficient $k$, the input frequency $f_{in}$ was set to $f_{pk2}$, ensuring that WPT operated at the upper resonant eigenmode. As $f_{sw}$ increases, the backscattered tone shifts farther away from $f_{pk2}$.
A distinct peak in the observed backscattering amplitude (Fig.~\ref{fig:model_sims}(d)) emerges near $f''_{pk} \approx f'_{pk1} \approx f_{pk1}$. This peak closely matches the lower resonance predicted by the reverse uplink TF $H_{BS}(s)$ in Fig.~\ref{fig:model_sims}(c), confirming that the condition $f_{sw}=f_{pk2}-f_{pk1}$ maximizes the backscatter modulation strength.
The slight discrepancy between the peak location in the time-domain simulation and that predicted by $H_{BS}(s)$ arises because the derivation of $H_{BS}(s)$ does not capture the time-varying perturbation of the tank introduced by the periodic switching of $C_{sw}$ in Eq.~\eqref{equ:Qt}.

\subsection{Downlink Model: Dual-Eigenmode-Enabled FSK}

Because the downlink RX is connected in parallel with the implant load, the downlink signal amplitude follows the same forward TF $H_{\textit{WPT}}(s)$ as the power delivery path. An efficient FSK downlink can be realized by switching the primary excitation frequency between the two resonant eigenmodes $f_{pk1}$ and $f_{pk2}$. As the system operates in the frequency-splitting regime, the downlink response is naturally enhanced at the two eigenmode peaks of the forward-link TF (Fig.~\ref{fig:model_sims}(a)).

A key advantage of this dual-eigenmode FSK is that the tone spacing is set by the eigenmode separation,
$\Delta f = f_{pk2} - f_{pk1}$, which increases with coupling strength in the frequency-splitting regime. Compared to conventional ``flat-FSK'' approaches that restrict both tones to the narrow high-efficiency region, using the eigenmode peaks provides substantially larger $\Delta f$, thereby enabling wider FSK tone spacing and improving demodulation robustness. Although the maximum PTE occurs in the relatively flat region between the two eigenmode peaks, operating at either peak incurs only a modest efficiency reduction (approximately 5--8\% in simulation, as shown in Fig.~\ref{fig:model_sims}(b)). In the proposed system, this small efficiency penalty is intentionally traded for the larger frequency spacing required for high-speed downlink FSK communication.

\section{Circuit Implementation}

Fig.~\ref{fig:sys_diagram} shows the high-level architecture of the proposed dual-eigenmode WPT and bidirectional data communication system.
The circuit architecture is directly guided by the dual-eigenmode operating principles established in Section~II. On the external (primary) side, a signal generator provides the WPT carrier and FSK downlink signals at the two resonant eigenmode frequencies, while a probe and oscilloscope, together with offline QPSK demodulation, serve as the external RX to recover the uplink backscattered data. The system uses a nominal resonant frequency of 450\,MHz to enlarge the eigenmode separation according to Eq.~\eqref{equ:w} and increase the available modulation bandwidth for a given loaded $Q$.
On the implantable (secondary) side, a custom 65\,nm CMOS IC integrates three key functional blocks. First, a tunable resonant network and rectifier establish the resonance condition, enable eigenmode alignment, and provide efficient AC–DC power conversion. Second, a QPSK backscatter TX generates the uplink data by modulating the effective load impedance using an eigenmode-aligned switching frequency. Third, an FSK RX demodulates the downlink data by exploiting the dual-eigenmode response of the inductive link. Uplink and downlink operation were configured separately during characterization, and automatic duplex control was not implemented in this prototype. The detailed implementation of these circuit blocks is described in the following subsections.

\subsection{Eigenmode-Tuned Capacitor Bank and Rectifier}

Fig.~\ref{fig:tx}(a) shows the simplified schematics of the secondary-side capacitor bank, the backscatter modulator, and the power rectifier. The secondary tank is formed by $L_2$ and $C_2$, while backscatter modulation is implemented using a switchable capacitor $C_{sw}$.
In practice, process variation, packaging parasitics, and PCB loading can shift the effective resonance frequencies away from the designed eigenmodes $f_{pk1}$ and $f_{pk2}$, degrading both PTE and backscatter gain.
To compensate for these effects, both $C_2$ and $C_{sw}$ are implemented as digitally programmable capacitor banks.
The resonant capacitor $C_2$ is tunable from 270\,fF to 1.7\,pF with a step of 44.6\,fF  to align the primary and secondary resonances, while $C_{sw}$ is programmable from 57\,fF to 399\,fF with a step of 57\,fF to adjust the backscatter modulation strength. A larger $C_{sw}$ increases the impedance perturbation and hence the backscatter modulation index, improving uplink SNR, but its time-averaged value also detunes the tank and lowers the WPT efficiency; $C_{sw}$ is therefore chosen as the smallest value providing adequate uplink amplitude, keeping the eigenmode shift and the associated PTE penalty small. A decimal-coded scheme is used to provide fine-tuning resolution. This tunability ensures robust dual-eigenmode operation across process and coupling variations.

\begin{figure}[!b]
    \centering \vspace{-5mm}
    \includegraphics[width=0.68\linewidth]{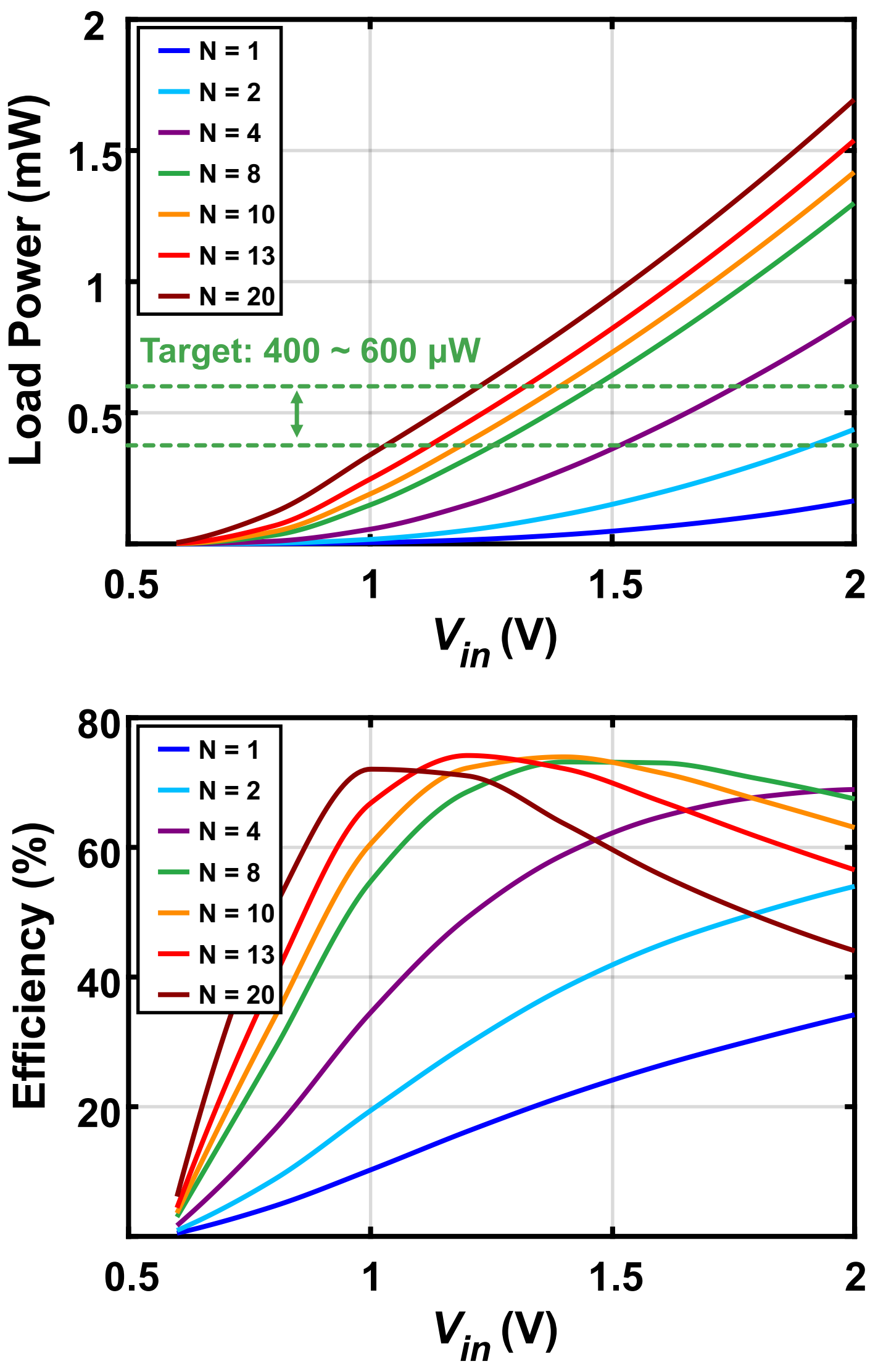} \vspace{-2mm}
    \caption{Simulated (top) load power and (bottom) PTE of the rectifier versus input voltage amplitude for different device multipliers $N$.}
    \label{fig:rec}
\end{figure}

A full-bridge differential rectifier converts the received WPT signal at $f_{pk2}$ into a DC supply. The rectifier adopts the cross-coupled transistors $M_{N}$ and $M_{P}$ to reduce the effective threshold voltage and improve conduction efficiency at high frequencies~\cite{Hsieh2015}. The transistor dimensions are optimized to balance conduction loss and reverse leakage. In this work, the rectifier is optimized for a target average load power of 400--600\,$\mu$W, representative of sub-milliwatt battery-free neural implants~\cite{10904677, muller2015, WPTmutiple}. In a complete implant system, the rectifier would be followed by a power management unit (PMU) with an energy storage element~\cite{kiani2015qmod, kim2017r3, zou2025pmu}, whose input resistance should exceed the minimum load resistance required for frequency splitting (Fig.~\ref{fig:kvsrl}). Fig.~\ref{fig:rec} shows the simulated load power and efficiency as functions of input amplitude and device sizing. The rectifier input is driven by a 510\,MHz sinusoidal source with a 2\,k$\Omega$ load, which emulates the PMU input at the target load power and satisfies this minimum load requirement. Increasing device width reduces on-resistance and improves power delivery, but increases parasitic capacitance and reverse current, degrading PTE. The unit transistor sizes are chosen as 600\,nm/100\,nm for $M_{P}$ and 300\,nm/100\,nm for $M_{N}$.
The optimal number of parallel unit devices is selected as $N=10$, achieving a peak rectifier efficiency of 75\%. Different target load conditions may lead to different optimal device sizing.

\subsection{Uplink Circuit: Eigenmode-Aligned QPSK Backscatter TX}

The backscatter TX operates with a modulation frequency $f_{LO}=f_{sw}=f_{pk2}-f_{pk1}$, such that the lower modulation sideband aligns with the lower eigenmode resonance at $f_{pk1}$, maximizing the uplink backscatter gain.
QPSK modulation is selected over ASK and FSK to improve both link robustness and backscatter transmission efficiency. Unlike ASK, QPSK utilizes constant-envelope modulation, minimizing disturbance to the concurrent WPT and improving resilience to amplitude fluctuations caused by dynamic coupling variations. FSK is not adopted because generating multiple tones requires additional frequency-generation circuitry, resulting in significant power overhead. In contrast, QPSK achieves high data rates using only a single oscillator and a low-power phase selector.

In this work, a ring oscillator (RO)-based voltage-controlled oscillator (VCO) is used to generate the switching frequency $f_{LO}$. The RO architecture is selected due to its compact implementation and ability to directly provide multi-phase outputs without the need for an additional phase interpolator. The designed VCO consists of four differential delay stages, producing eight evenly spaced phases. Compared with a two-stage implementation, the additional stages reduce the oscillation frequency while maintaining adequate phase noise performance and covering the required tuning range. An off-chip bias current sets the oscillation frequency to match the target eigenmode spacing.
\par
\begin{figure}[!t]
    \centering \vspace{-5mm}
    \includegraphics[width=0.8\linewidth]{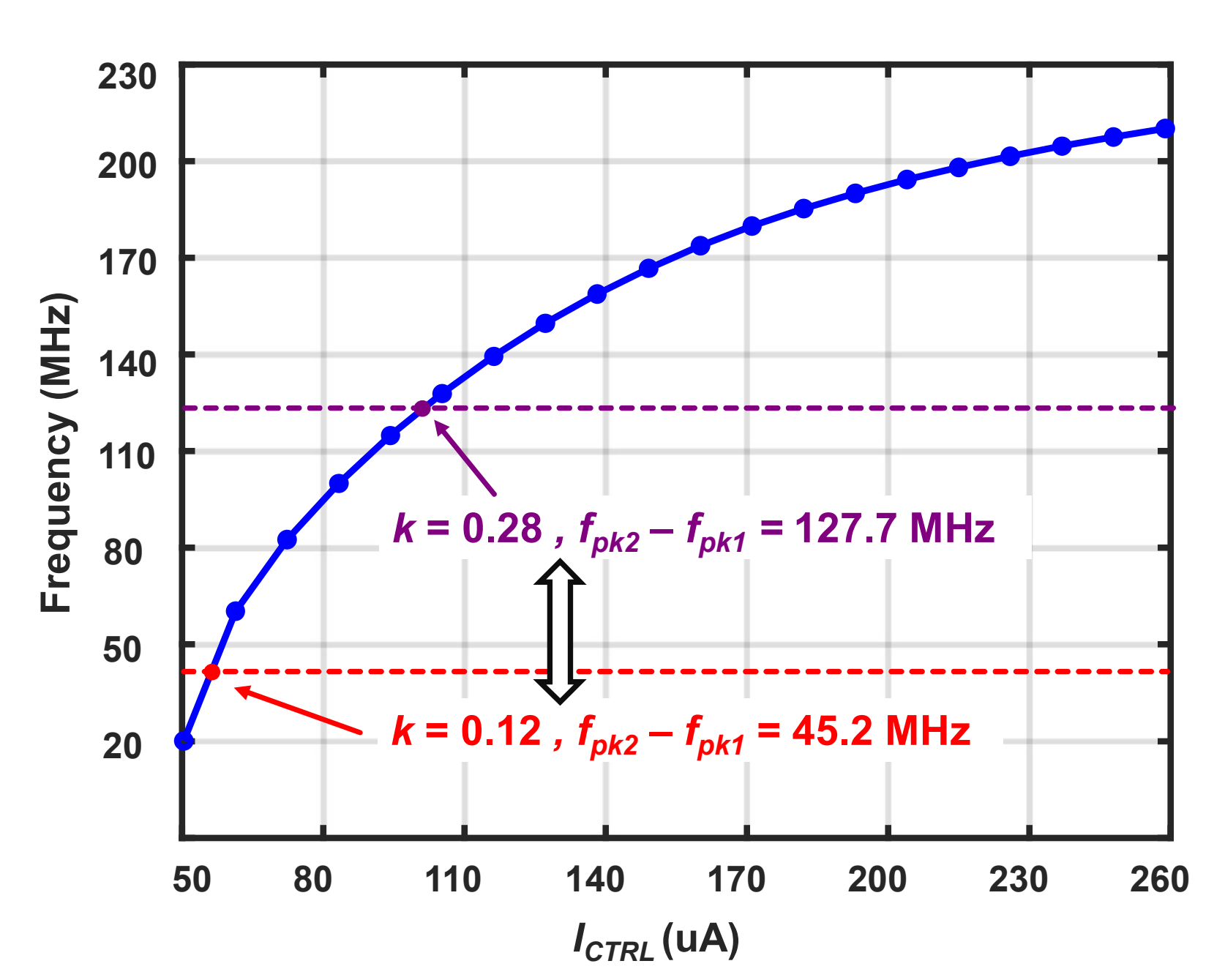} \vspace{-3mm}
    \caption{Simulated backscatter TX VCO tuning range for generating $f_{LO}$ as the eigenmode frequency separation varies with the coupling coefficient $k$.}
    \label{fig:VCO_range}
\end{figure}

As shown in Fig.~\ref{fig:model_sims}, the eigenmode frequency separation varies with the coupling coefficient $k$, requiring the VCO to support a wide tuning range. Specifically, $f_{LO}$ should cover approximately 45.2\,MHz to 127.7\,MHz as the targeted $k$ varies from $k=0.12$ to 0.28. This range reflects typical coupling coefficients for centimeter-scale transcutaneous coils across 5--13\,mm shallow implantation depths~\cite{8410809, 9365781, 11229985, van2009inductive}. Each delay stage consists of differential inverters, a weak latch to sustain oscillation, and a bias-controlled tail current source for frequency tuning. The tail current controls the output-node discharge time while the weak latch sustains differential switching. The tuning curve in Fig.~\ref{fig:VCO_range}, simulated at the TT corner with a 1\,V supply, spans approximately 20--210\,MHz as $I_{\mathrm{CTRL}}$ increases from 50 to 260\,$\mu$A. Additional simulations yield a maximum frequency of 191\,MHz at SS/0.9\,V and a minimum frequency of 43.6\,MHz at FF/1.1\,V, supporting coverage of the required eigenmode spacing under these process and supply conditions.

\begin{figure*}[!b]
    \centering
    \includegraphics[width=.85\linewidth]{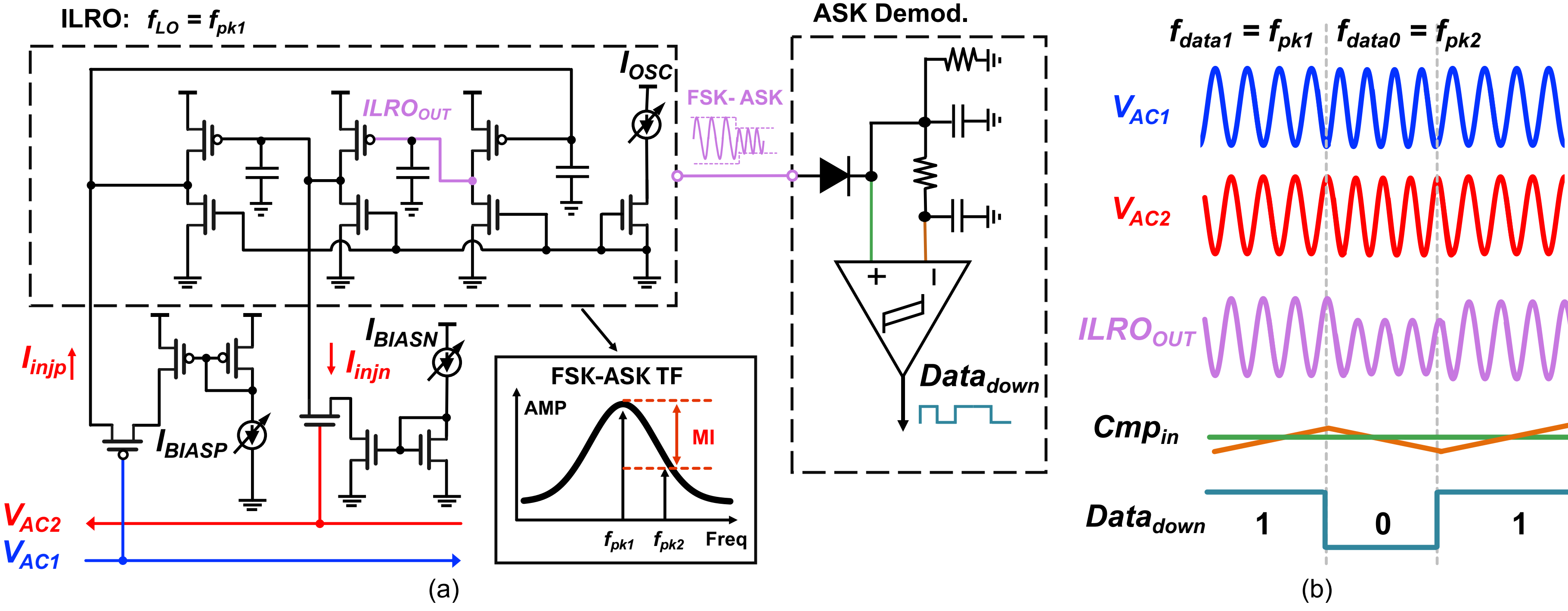} \vspace{-3mm}
    \caption{(a) Circuit schematic of the proposed FSK-to-ASK demodulator. (b) Time-domain operation of the FSK-to-ASK conversion process.}
    \label{fig:rx}
\end{figure*}

A phase multiplexer (MUX) selects one of four quadrature phases from the VCO according to the input data, directly mapping the input symbols to phase states and enabling QPSK modulation. The resulting control signal drives the switching of $C_{sw}$, which modulates the reflected impedance of the secondary resonator and generates the QPSK backscatter signal observed at the primary side.

\subsection{Downlink Circuit: Dual-Eigenmode-Enabled FSK RX}

The downlink RX demodulates the FSK signal embedded in the WPT link using a non-coherent architecture to minimize both power consumption and circuit complexity. As described in Section II, the downlink data is encoded by switching the excitation frequency between the two eigenmode frequencies $f_{pk1}$ and $f_{pk2}$. To efficiently recover this information, an FSK-to-ASK conversion approach is adopted~\cite{7307268,7091966}.

In this work, a single ILRO with dual injection nodes is employed, as shown in Fig.~\ref{fig:rx}. Rather than using two separate ILROs with single-node injection as in~\cite{WPTpark}, the proposed single ILRO with dual injection nodes reduces power consumption while improving the FSK-to-ASK conversion gain through differential injection.

A three-stage ILRO is implemented, leveraging its inherently low quality factor to extend the injection-locking range. Each delay cell consists of a PMOS common-source gain stage, a load capacitor, and an NMOS transistor biased in the linear region to provide resistive loading and generate a non-rail-to-rail output swing. The free-running frequency of the ILRO can be adjusted by the oscillator bias current $I_{OSC}$. The injection-locking strength is tunable and determined by the ratios $I_{BIASP}/I_{OSC}$ and $I_{BIASN}/I_{OSC}$, and the locking range can be adjusted by varying $I_{BIASN}$ and $I_{BIASP}$~\cite{4456785}.

The differential WPT/FSK signals $V_{AC1}$ and $V_{AC2}$ are applied to the gates of PMOS and NMOS injection transistors, respectively. This generates injection currents $I_{injp}$ and $I_{injn}$ into two of the three ILRO oscillation nodes. Since the common-mode voltage of $V_{AC1}$ and $V_{AC2}$ is determined by the rectifier and varies with WPT loading and coupling distance, applying the differential signals to opposite-type transistors ensures that at least one injection path remains active under extreme conditions, improving the RX sensitivity.

At the output of the ILRO, the FSK-modulated signal at $f_{pk1}$ and $f_{pk2}$ is converted into an ASK signal, and the resulting ASK modulation index (MI) depends on the ILRO TF and the frequency separation $f_{pk2} - f_{pk1}$, as illustrated in Fig.~\ref{fig:rx}(a). In this design, the FSK-to-ASK conversion gain is maximized by setting the ILRO's free-running frequency at $f_{pk1}$ and by increasing the injection strength. The simulated maximum locking range of the ILRO is 252 MHz to 587 MHz when $f_{pk1}$ = 390 MHz. Finally, the frequency-splitting link characteristics enable a large MI while retaining high PTE at the selected eigenmode operating frequencies.

The ILRO output is subsequently passed through an RC lowpass-filter-based envelope detector to extract the envelope of the ASK signal. A comparator then processes the filtered signal using the extracted envelope as a dynamic threshold to recover the demodulated baseband data. Since the FSK-to-ASK conversion gain directly impacts the achievable signal-to-noise ratio, it plays a critical role in determining the overall RX bit-error-rate (BER) performance.

\section{Experimental Results}

\subsection{Chip and Coil Fabrication and Experimental Setup}
\begin{figure}[!b]
    \centering \vspace{-5mm}
    \includegraphics[width=.98\linewidth]{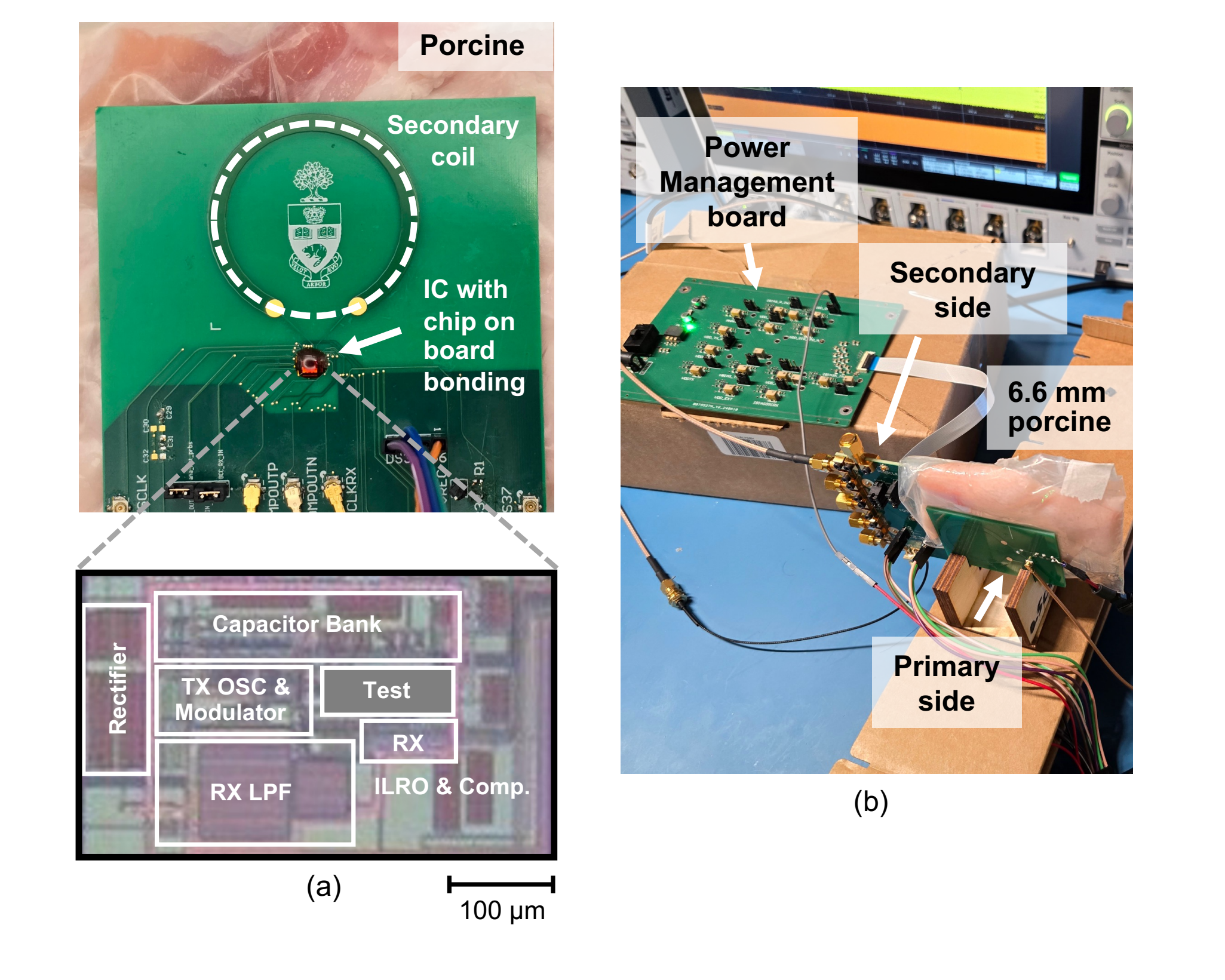} \vspace{-1mm}
    \caption{(a) Micrograph of the fabricated 65\,nm CMOS prototype and the custom PCB, which includes the printed coil and the chip mounted via CoB bonding. (b) \textit{Ex vivo} measurement setup for evaluating the frequency-splitting-based WPT and bidirectional data link. }
    \label{fig:exp_setup}
\end{figure}

The prototype chip was fabricated in a 65\,nm CMOS process and mounted onto a custom PCB using direct chip-on-board (CoB) bonding. The PCB integrates the secondary resonant coil used for WPT and data communication.
Fig.~\ref{fig:exp_setup}(a) shows the micrograph of the fabricated IC together with the fabricated PCB and printed coil.
The coil design is optimized to provide sufficiently strong coupling for frequency splitting while maintaining a high quality factor for efficient WPT.
Increasing the coil area strengthens coupling but also increases parasitic self-capacitance and reduces the quality factor, creating a trade-off between coupling and coil quality factor. The final design employs identical one-turn circular TX and RX coils fabricated on FR4 substrates, each with a radius of 1.6\,cm, an inductance of about 89\,nH, and an unloaded quality factor of 86 at 450\,MHz, as measured using an impedance analyzer. The TX side has a fixed capacitor of 1.4\,pF to resonate with the inductor coil, while the RX side is tuned by the on-chip programmable capacitor bank.
The prototype IC and inductive link were characterized on the bench and subsequently evaluated \textit{ex vivo}. The experimental setup is shown in Fig.~\ref{fig:exp_setup}(b). A 6.6\,mm-thick porcine tissue sample is placed between the TX and RX coils to emulate biological tissue loading~\cite{gabriel1996dielectric}. Based on the Ansys HFSS simulations, the coupling coefficient is around 0.22 for the setup, exceeding the splitting threshold.

At the primary side, the resonator is directly driven by an R\&S SMW200A vector signal generator. A voltage attenuator consisting of a 10\,k$\Omega$ resistive voltage divider is used, followed by a Tektronix TDP1500 probe connected to the primary side of the inductor coil to measure the backscattered signal without loading the WPT link. The attenuator is necessary to isolate the probe's input capacitance from the resonator, as direct connection would shift the TX's resonant frequency and degrade the link performance.

\subsection{Measurements of Frequency-Splitting and WPT}

\begin{figure}[!t]
    \centering \vspace{-5mm}
    \includegraphics[width=0.7\linewidth]{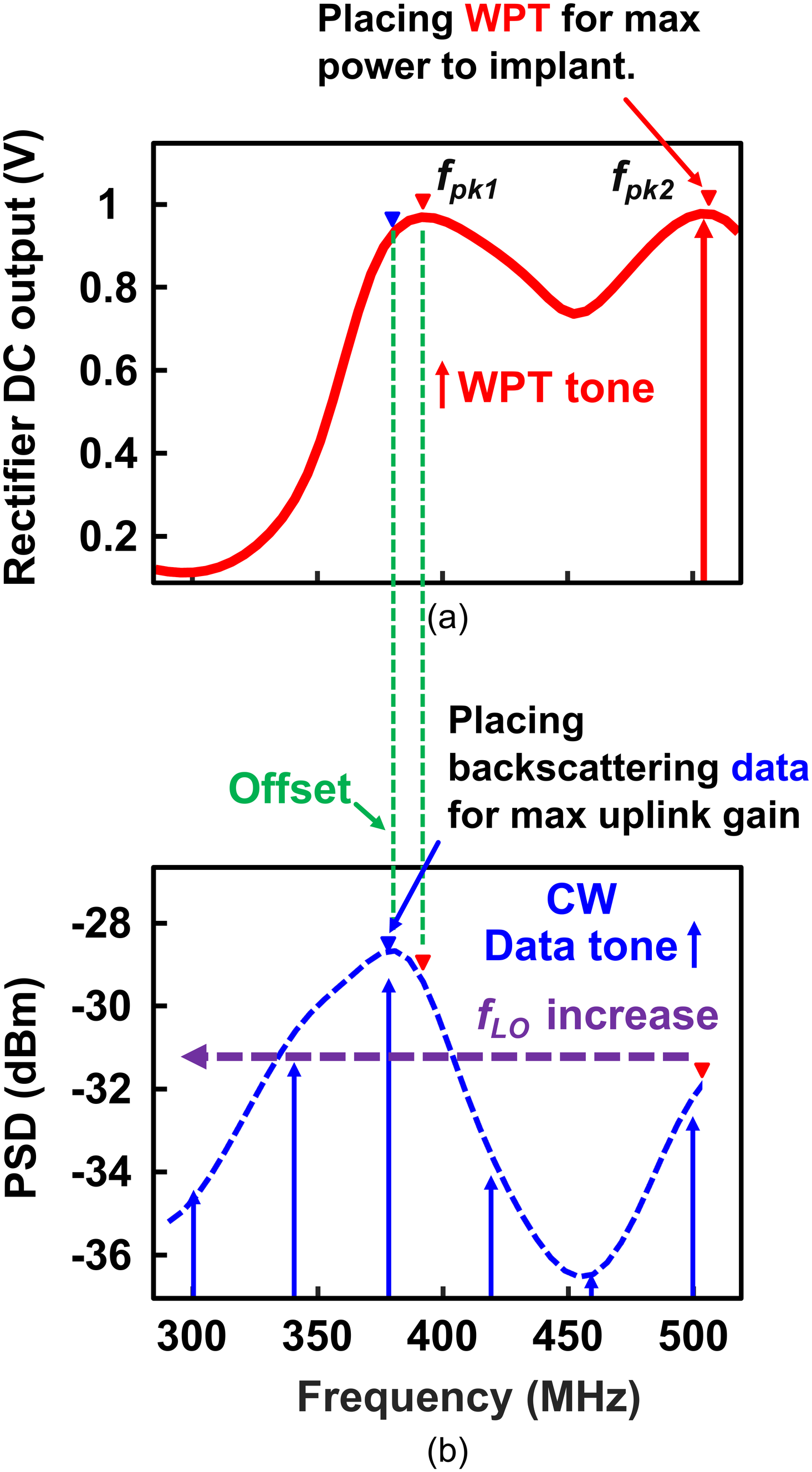}\vspace{-3mm}
    \caption{(a) Measured rectifier DC output voltage versus input frequency, showing dual-eigenmode peaks with the WPT carrier placed at $f_{pk2}$ for maximum power delivery. (b) Measured backscatter signal amplitude by sweeping $f_{LO}$.}
    \label{fig:tfm}
\end{figure}

The forward WPT and backscatter responses are measured separately to experimentally verify their spectral correlation and eigenmode alignment. The forward WPT response is characterized by sweeping the carrier frequency at a constant generator output power of 3\,dBm at the primary side and measuring the rectifier DC output across a 2\,k$\Omega$ load at the secondary side. This load satisfies the minimum load requirement in Fig.~\ref{fig:kvsrl} and emulates a possible PMU input at the target average load power. The rectifier-output sweep provides an experimental estimate of the forward WPT response, incorporating circuit parasitics and the rectifier's frequency-dependent AC--DC conversion response. As shown in Fig.~\ref{fig:tfm}(a), the two distinct peaks at $f_{pk1}=390$\,MHz and $f_{pk2}=510$\,MHz identify the dual-eigenmode behavior of the loaded link.

The backscatter response is subsequently characterized by setting the WPT carrier to $f_{pk2}$ and sweeping the on-chip VCO frequency $f_{LO}$ while monitoring the backscattered signal amplitude at the primary coil. The VCO output drives the backscattering switch without data modulation to generate a CW tone. As shown in Fig.~\ref{fig:tfm}(b), the backscattered amplitude reaches its maximum near $f_{pk1}$, confirming the close alignment of the resonant peaks. The additional $1/(sC_1)$ factor in Eq.~\eqref{equ:VL1} shifts the backscatter gain peak, while switching $C_{sw}$ further perturbs the tank resonance beyond the first-order approximation. These effects account for a small offset between the peak locations.

The AC--DC PTE, $\eta_{AC-DC}$, is defined as:
\begin{equation}
    \eta_{AC-DC} = \frac{P_{Load}}{P_{L1}}
    = \frac{P_{Load}}{P_{G} \times (1 - |\Gamma|^2)} = \eta_{\textit{WPT}} \times \eta_{rec} \text{,}
\end{equation}
where $P_{Load}$ is the rectified power delivered to the load resistor at the operating frequency, $P_{L1}$ is the power delivered to the primary-side inductor, $P_{G}$ is the forward power generated by the signal source, and $\Gamma$ is the reflection coefficient caused by the impedance mismatch between the 50\,$\Omega$ source and the primary-side resonant tank. To account for the power-dependent input impedance of the rectifier, $\Gamma$ is measured using a network analyzer configured at the same excitation power level as the signal source.

\begin{figure}[!t]
    \centering \vspace{-5mm}
    \includegraphics[width=0.73\linewidth]{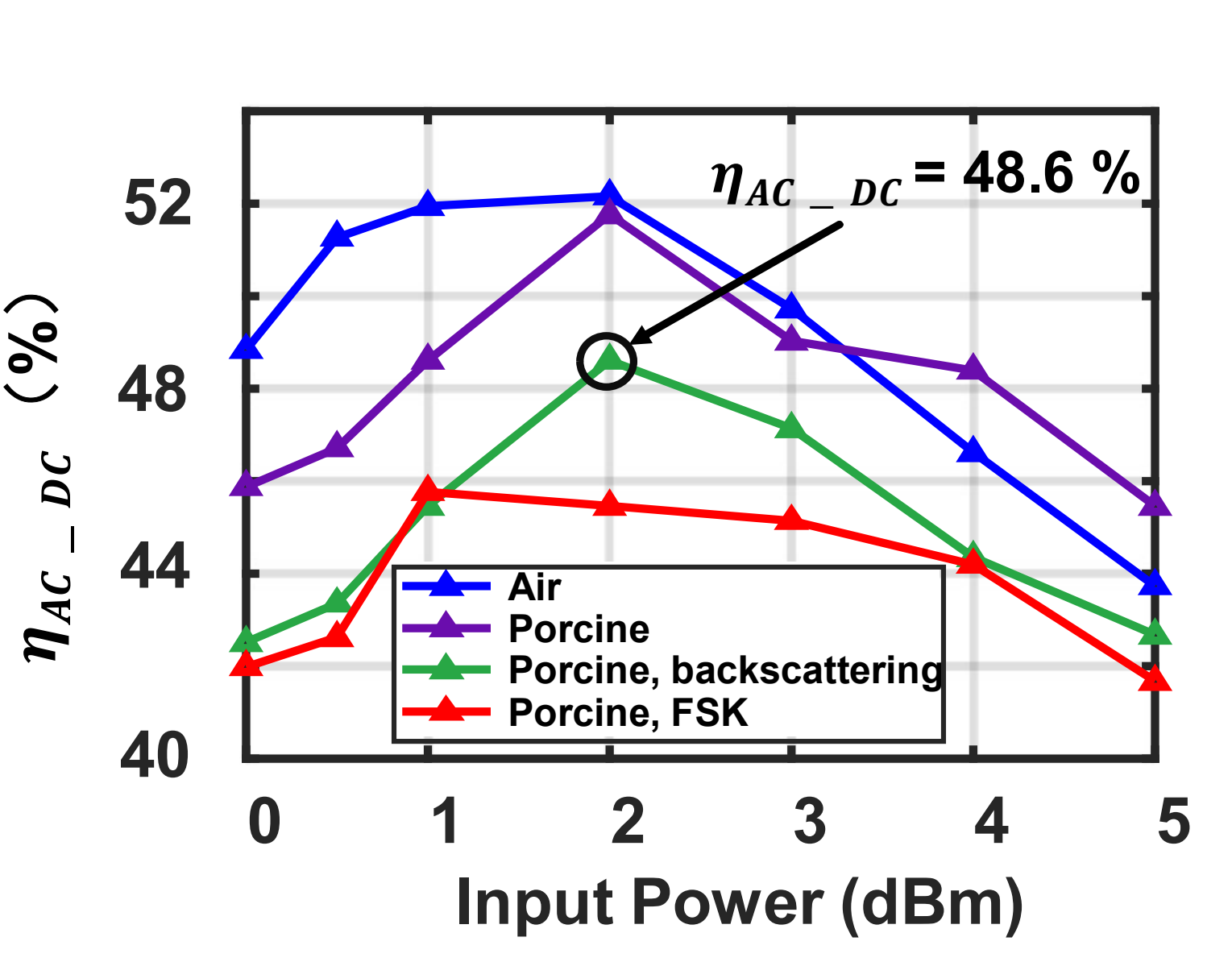} \vspace{-2mm}
    \caption{Measured WPT AC-DC PTE $\eta_{AC-DC}$ versus input power.}
    \label{fig:measure_eff}
\end{figure}

The measured $\eta_{AC-DC}$ for $R_L = 2\,\mathrm{k}\Omega$ is shown in Fig.~\ref{fig:measure_eff}.
The $\eta_{AC-DC}$ varies with input power because the rectifier efficiency changes with input amplitude, with a peak occurring at an input power of 2\,dBm. When the backscattering uplink is activated ($C_{sw} = 114$\,fF), the peak $\eta_{AC-DC}$ decreases by approximately 3.6 percentage points to 48.6\%. This reduction stems from the time-averaged secondary capacitance during modulation. With $S(t)$ at 50\% duty cycle, the average parallel capacitance increases by $C_{sw}/2$, slightly shifting the eigenmode frequencies and moving the WPT carrier away from the optimal resonance peak of the link TF. For the FSK downlink, $\eta_{AC-DC}$ is defined as the average efficiency at the two eigenmode frequencies of the WPT TF. Under FSK modulation, $\eta_{AC-DC}$ decreases to 45.8\%, averaged from 41.4\% at $f_{pk1}$ and 50.2\% at $f_{pk2}$. This asymmetry arises because the rectifier was optimized for a 510\,MHz input at $f_{pk2}$ (Section~III-A). At $f_{pk1}$, the different secondary voltage amplitude and rectifier input impedance shift it away from its peak-efficiency condition (Fig.~\ref{fig:rec}). In a complete implant system, a PMU with an energy-storage element would buffer data-pattern-dependent variations in rectified power and regulate the chip supply.

At the 2\,dBm peak-efficiency operating point with backscattering enabled, a conservative power-balance estimate, assuming all non-delivered power is absorbed within 1\,g of tissue, bounds the local SAR at 0.81\,W/kg, below the 1.6\,W/kg limit~\cite{FCC1310, IEEEC951}.

\subsection{Measurements of High-Speed Bidirectional Data Links}

The external TX provides the continuous WPT carrier at 510\,MHz ($f_{pk2}$), while the backscattered signal is centered at 390\,MHz ($f_{pk1}$). Guided by the measured forward WPT TF in Fig.~\ref{fig:tfm}, the on-chip VCO is tuned to $f_{sw}=f_{pk2}-f_{pk1}$. At $f_{sw}=120$\,MHz, the measured free-running RMS phase error is $10.4^\circ$, integrated from 100\,kHz to 100\,MHz offset.
\par
\begin{figure}[!t]
    \centering
    \includegraphics[width=.99\linewidth]{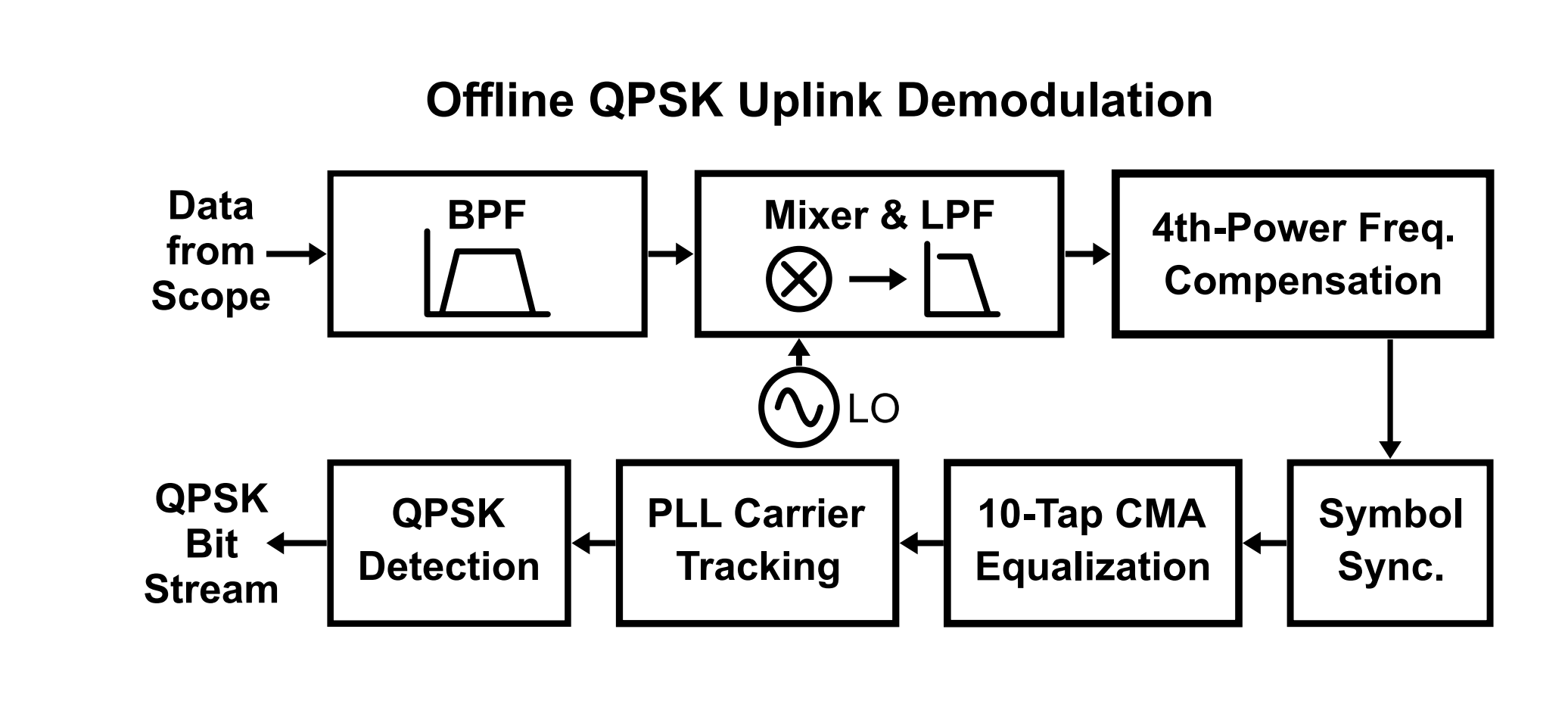} \vspace{-6mm}
    \caption{MATLAB-based offline post-processing flow used to demodulate the QPSK backscatter uplink waveform captured at the primary coil.}
    \label{fig:meas_rx_setup}
\end{figure}

The backscattered waveform is captured by an oscilloscope and demodulated offline in MATLAB, using carrier recovery and equalization to address phase errors and channel distortion~\cite{QPSK1,QPSK2,QPSK3}. A real-time external uplink receiver was not implemented in this work. The processing flow in Fig.~\ref{fig:meas_rx_setup} comprises bandpass filtering, downconversion, and lowpass filtering, with the BPF bandwidth approximately twice the symbol rate and the LPF cutoff approximately equal to the symbol rate (60 or 100\,MHz), followed by fourth-power coarse frequency-offset correction~\cite{komodromos2026oneweb} and symbol timing recovery. At $k=0.22$, the simulated lower- and upper-eigenmode 3\,dB bandwidths are approximately 41\,MHz and 42\,MHz, respectively. Although the 41\,MHz 3\,dB bandwidth of the lower eigenmode is narrower than the 100\,MSym/s symbol rate at 200\,Mb/s, reliable demodulation remains feasible when the channel contains no spectral nulls across the Nyquist band and the link SNR supports receiver equalization~\cite{proakis2008digital}. Approximating this eigenmode as a single resonant peak (Fig.~\ref{fig:model_sims}(c)), the response rolls off smoothly by about 8.4\,dB at the $\pm 50$\,MHz Nyquist edges of the 200\,Mb/s signal rather than imposing a sharp cutoff, making linear ISI rather than irreversible spectral loss the dominant impairment. Inverting this smooth rolloff across the Nyquist band with a linear equalizer cancels linear ISI with a theoretical noise enhancement penalty of approximately 4.7\,dB relative to a flat channel~\cite{proakis2008digital}, which is manageable at short range where the raw link SNR is high. With no TX pulse shaping, a 10-tap CMA equalizer mitigates the ISI caused by amplitude and group-delay variations across the wideband signal~\cite{godard1980equalization}. A second-order PLL then tracks residual carrier frequency and phase errors before QPSK decoding~\cite{komodromos2026oneweb,rosenthal2019neurodisc}. Equalization reduces the measured EVM from 12.44\% to 10.82\% at 120\,Mb/s and from 24.76\% to 21.89\% at 200\,Mb/s. At 200\,Mb/s, this EVM reduction increases the effective QPSK SNR from about 12.1\,dB to 13.2\,dB (corresponding to an idealized AWGN BER improvement from $2.7\times10^{-5}$ to $2.5\times10^{-6}$), supporting the measured BER $<1\times10^{-5}$. The measured EVM and BER reflect the combined effects of VCO phase noise, phase-MUX switching transients, data-dependent phase errors, channel ISI, and equalizer noise enhancement. Using the same VCO, phase MUX, and link distance at 120\,Mb/s reduces channel ISI and switching-transient effects, yielding 10.82\% EVM ($\le 6.2^\circ$ total post-tracking RMS phase error) and BER $<10^{-6}$ after equalization.
\par
A practical primary-side receiver could implement analog carrier rejection before amplification and I/Q downconversion, followed by baseband lowpass filtering and digitization. The 120\,MHz separation ($f_{sw}$) between the data band center and the WPT carrier ($\sim$40\,dB above the backscatter peak) enables analog carrier suppression, reducing front-end overload risk and ADC dynamic-range requirements. After I/Q downconversion, a 100\,MHz baseband lowpass filter precedes the ADC, requiring a sampling rate $>200$\,MS/s per I/Q channel. The analog filters should preserve the data bandwidth and limit additional group-delay distortion, while carrier recovery, timing recovery, and equalization could be implemented in FPGA or ASIC hardware.

\begin{figure}[!b]
    \centering     \includegraphics[width=.85\linewidth]{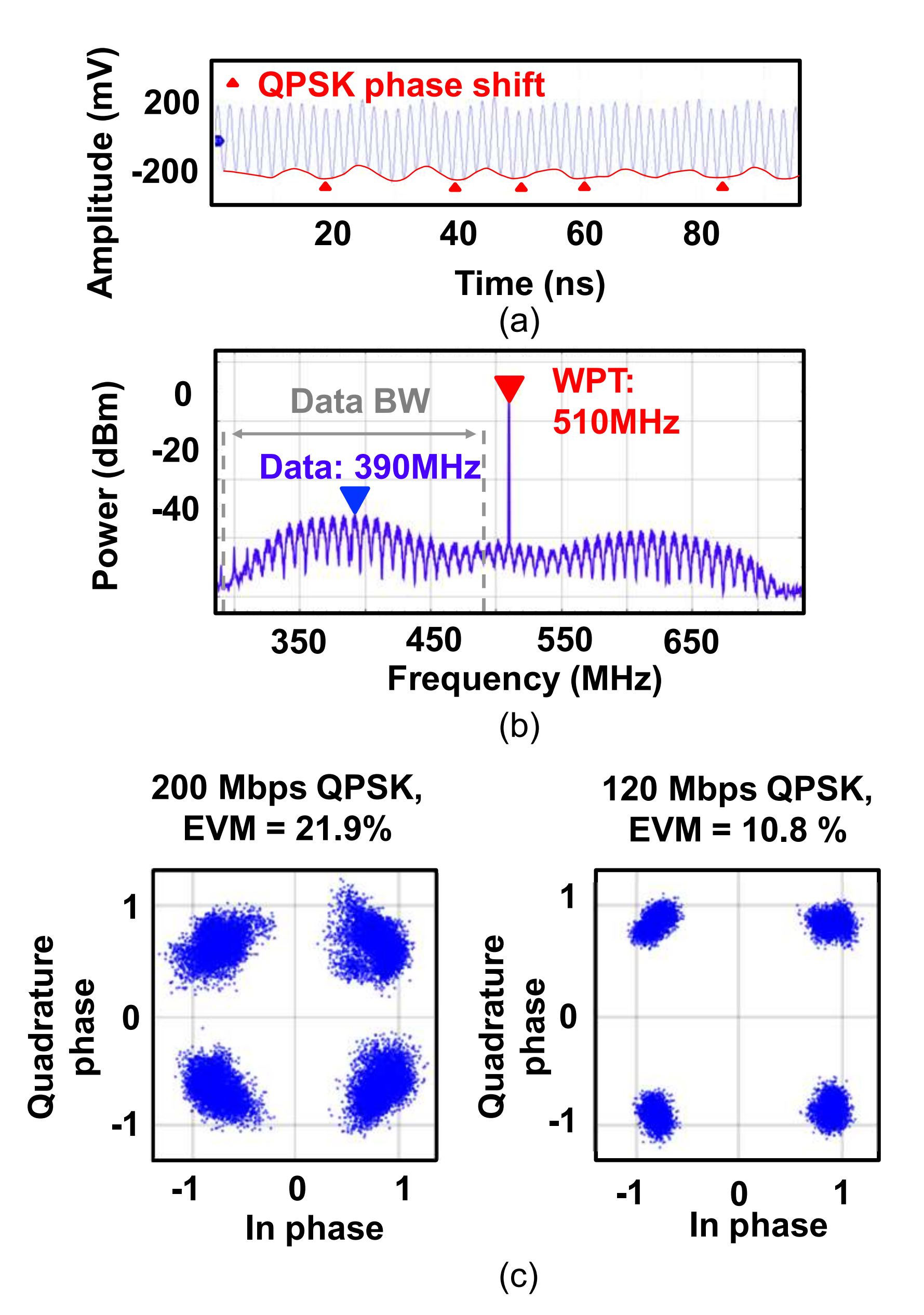} \vspace{-3mm}
    \caption{Measured uplink performance using QPSK backscatter modulation. (a) Time-domain waveform illustrating QPSK phase transitions measured by the probe at the primary side. (b) FFT spectrum of the measured QPSK signal showing the backscattered data centered at $f_{pk1}$ with the WPT tone at $f_{pk2}$. (c) Measured constellations achieving 200\,Mb/s with an EVM of $21.9\%$ and 120\,Mb/s with an EVM of $10.8\%$.}
    \label{fig:measurement_uplink}
\end{figure}
\begin{figure}[!t]
    \centering     \includegraphics[width=.85\linewidth]{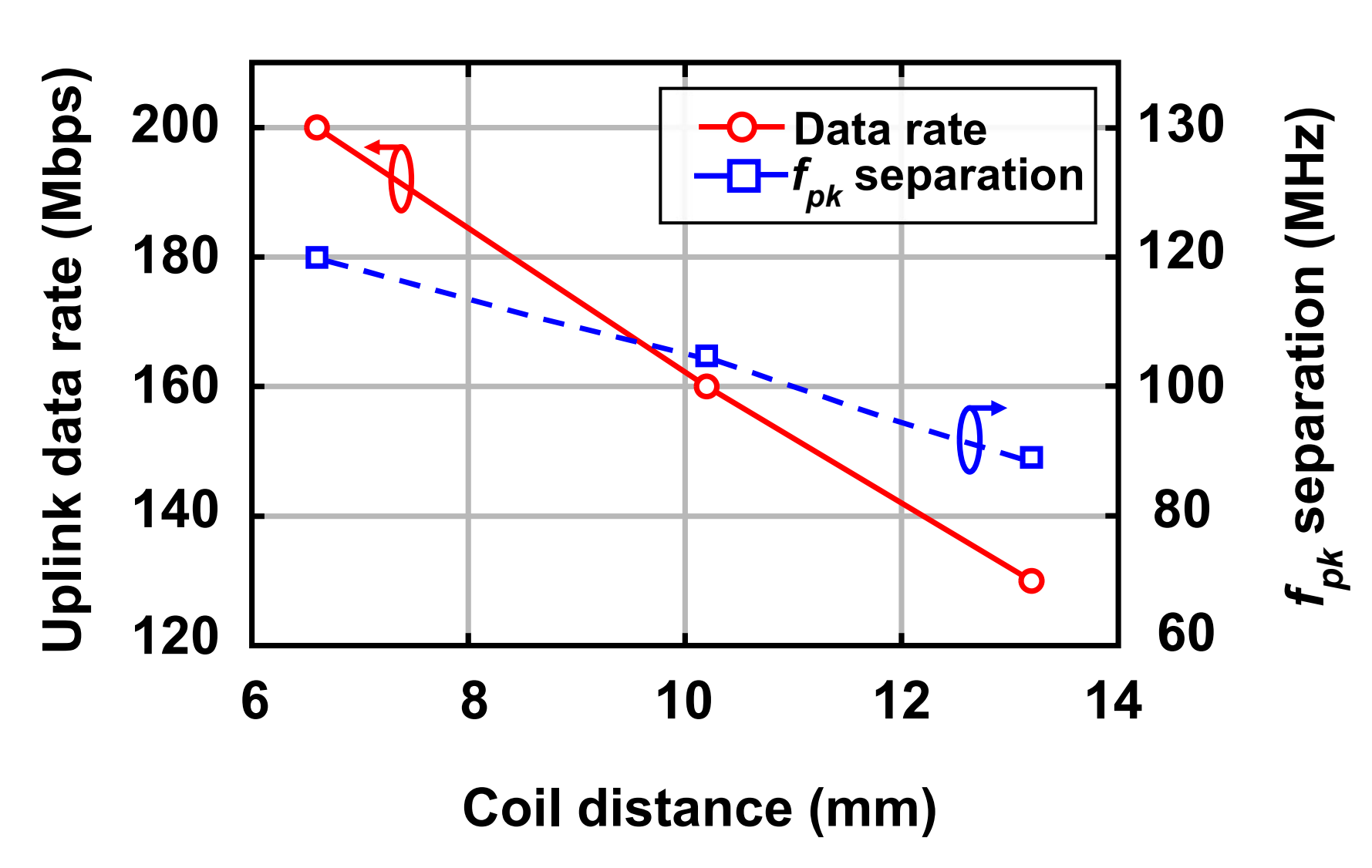} \vspace{-3mm}
    \caption{Maximum QPSK uplink data rate in air at different TX--RX coil separations with BER $<10^{-5}$.}
    \label{fig:measurement_se}
\end{figure}
\begin{figure}[!b]
    \centering
    \includegraphics[width=.75\linewidth]{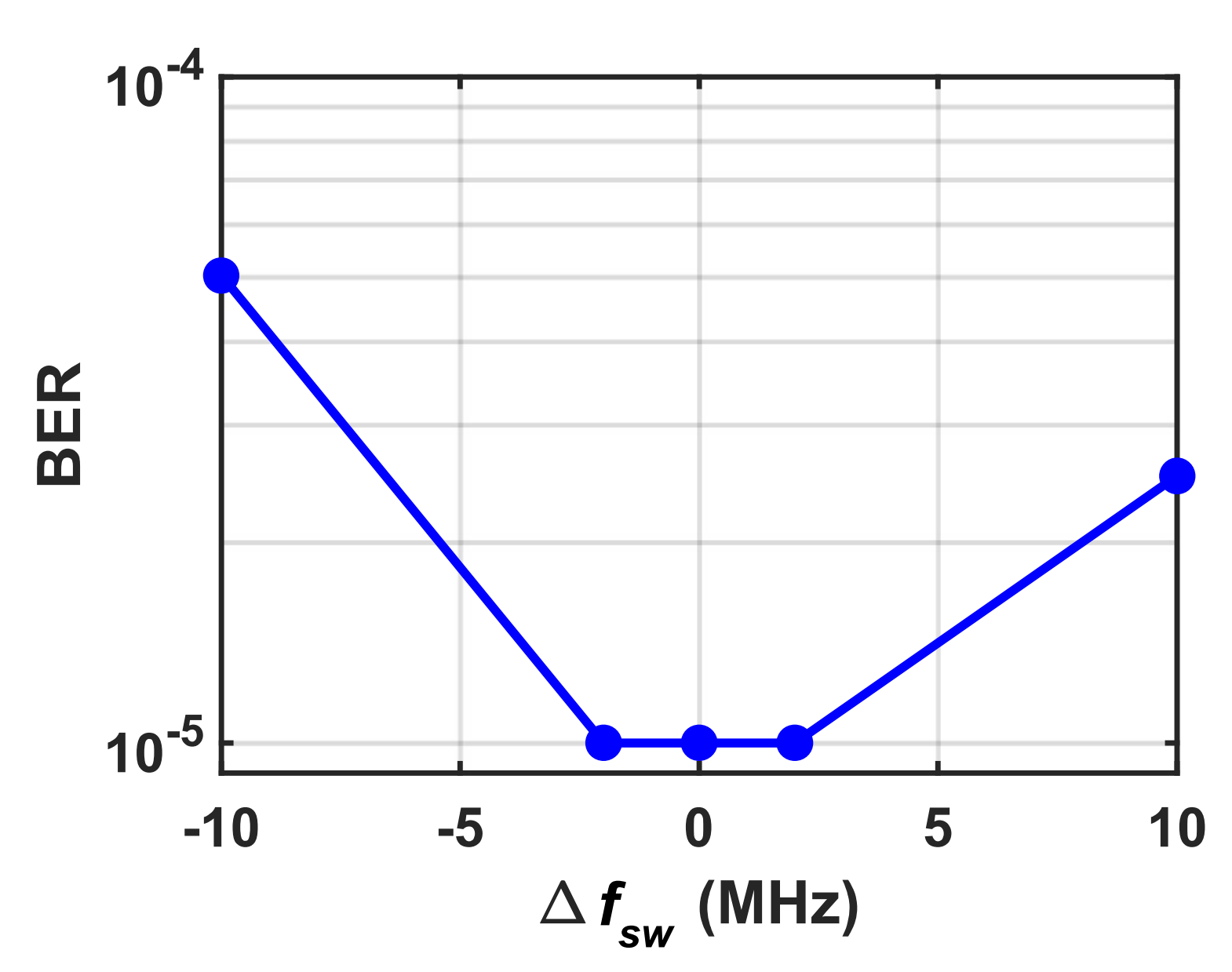} \vspace{-3mm}
    \caption{Measured BER versus LO frequency detuning at a 6.6-mm TX-RX separation.}
    \label{fig:measurement_detune}
\end{figure}

The measured time-domain waveforms of the QPSK backscatter uplink, the FFT spectrum at the external RX, and the constellation diagrams are shown in Fig.~\ref{fig:measurement_uplink}. The WPT carrier is approximately 40\,dB above the backscatter spectral peak. The subcarrier-to-symbol-rate ratios are 1.2 at 200~Mb/s and 2.0 at 120~Mb/s. Without TX pulse shaping, the upper first null lies 20\,MHz below the carrier at 200\,Mb/s and 60\,MHz below it at 120\,Mb/s. For the 200\,Mb/s spectrum in Fig.~\ref{fig:measurement_uplink}(b), the measured 99\% occupied bandwidth of the lower sideband is 177\,MHz (within the 200\,MHz first-null span), and the periodic 8.3\,MHz lobes arise from generating the QPSK phase-selection bits from a single on-chip 7-bit PRBS register (creating an effective 12-symbol orthogonal shift, $\Delta f = R_s/12$). Further increasing the data rate broadens the signal across the finite-bandwidth channel, increasing channel distortion and making carrier rejection more difficult, which can raise receiver dynamic-range requirements. Using an on-chip 7-bit PRBS, the backscatter uplink achieves $200\,\text{Mb/s}$ with BER $<1\times10^{-5}$ and $120\,\text{Mb/s}$ with no errors over $10^{6}$ bits (BER $<10^{-6}$). The BER improvement over the conference result~\cite{10904677} comes from more accurate offline frequency synchronization. Consuming only 134\,$\mu$W of total power, the TX yields a state-of-the-art uplink energy efficiency of 0.67\,pJ/b. This value accounts only for the implant-side TX circuitry and excludes the external WPT carrier and receiver power.
To assess the robustness of the frequency-splitting-based uplink to coupling variations, the TX--RX coil separation was swept, and the eigenmode frequency separation together with the maximum achievable QPSK uplink data rate were measured, as plotted in Fig.~\ref{fig:measurement_se}. As the separation increases, the coupling coefficient decreases, narrowing the eigenmode frequency separation and weakening the backscattered signal amplitude received at the primary coil. The uplink sustains 130\,Mb/s at a coil separation of 13.2\,mm. Complementing this coupling sweep, Fig.~\ref{fig:measurement_detune} quantifies tolerance to VCO frequency detuning, $\Delta f_{sw}=f_{sw}-(f_{pk2}-f_{pk1})$, at a fixed coil separation. The measured BER remains approximately $10^{-5}$ at $\pm2$\,MHz detuning and below $3\times10^{-5}$ and $5\times10^{-5}$ at $+10$\,MHz and $-10$\,MHz, respectively, demonstrating tolerance to imperfect frequency alignment and providing a tuning-accuracy target for future eigenmode tracking. Although axial, lateral, and angular offsets all act primarily through $k$, these measurements characterize axial separation (with manual VCO retuning) and LO detuning but do not establish tolerance to lateral displacement or angular tilt, which depends on coil geometry and operating conditions. Characterizing mechanical misalignment and evaluating adaptive tuning under these conditions remain future work.


\begin{figure}[!t]
    \centering
    \includegraphics[width=.76\linewidth]{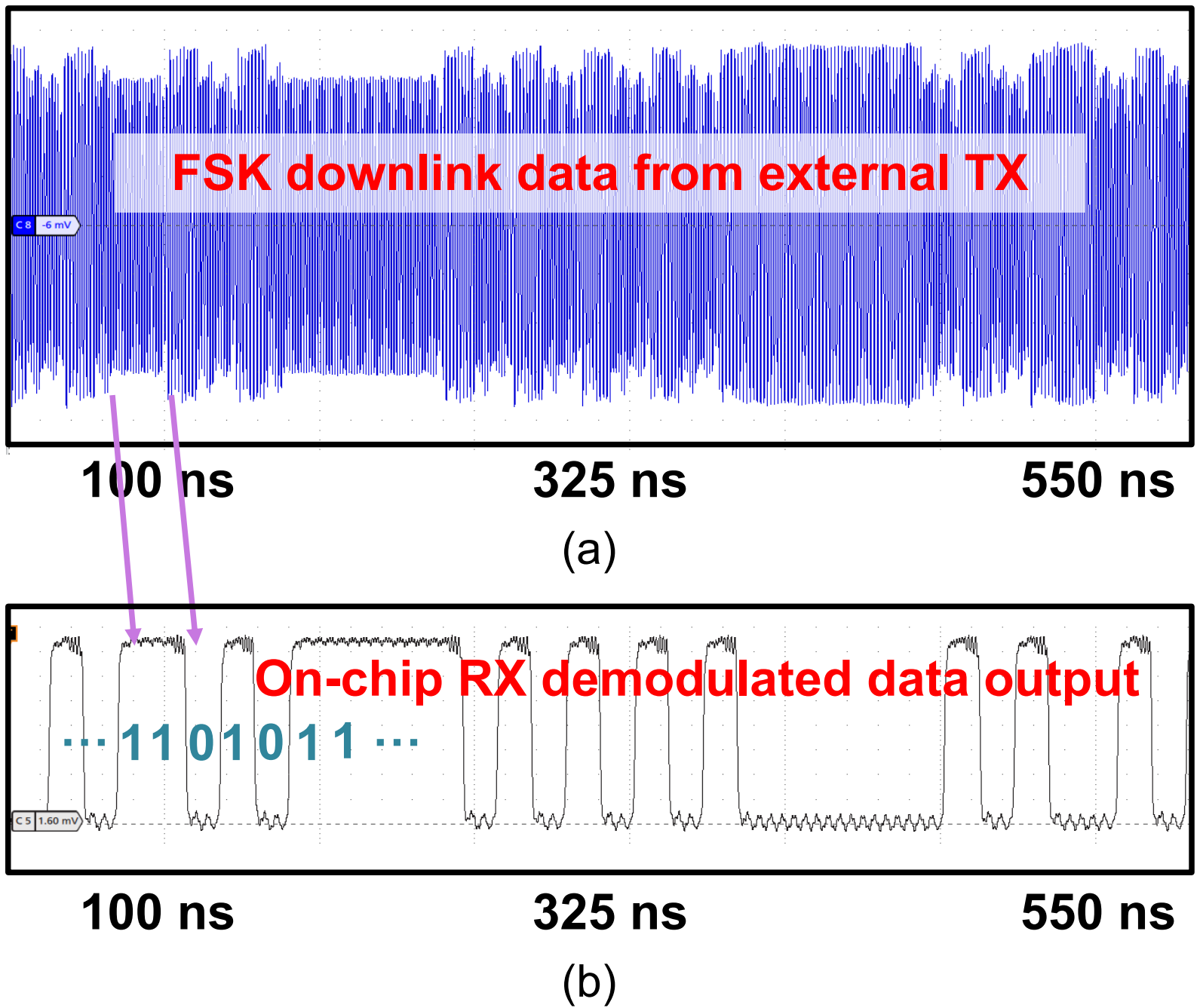}\vspace{-2mm}
    \caption{(a) FSK signals at the external TX and (b) measured output of the on-chip FSK-to-ASK RX.}
    \label{fig:measurement_downlink}
\end{figure}

To verify the on-chip FSK-to-ASK RX, a PRBS-driven RF waveform generator is used to provide both FSK-modulated downlink data and WPT at the two eigenmode frequencies of 390\,MHz and 510\,MHz with a coil separation of 6.6\,mm. The time-domain waveforms measured at the external coil and the decoded data output from the FSK-to-ASK RX are shown in Fig.~\ref{fig:measurement_downlink}. The measured downlink BER is below $10^{-5}$ when the waveform generator delivers an output power of 3\,dBm. The overall FSK-to-ASK RX power consumption is 1.3\,mW, corresponding to a downlink energy efficiency of 21.7\,pJ/b.

\begin{figure}[!b]
    \centering \vspace{-3mm}
    \includegraphics[width=.9\linewidth]{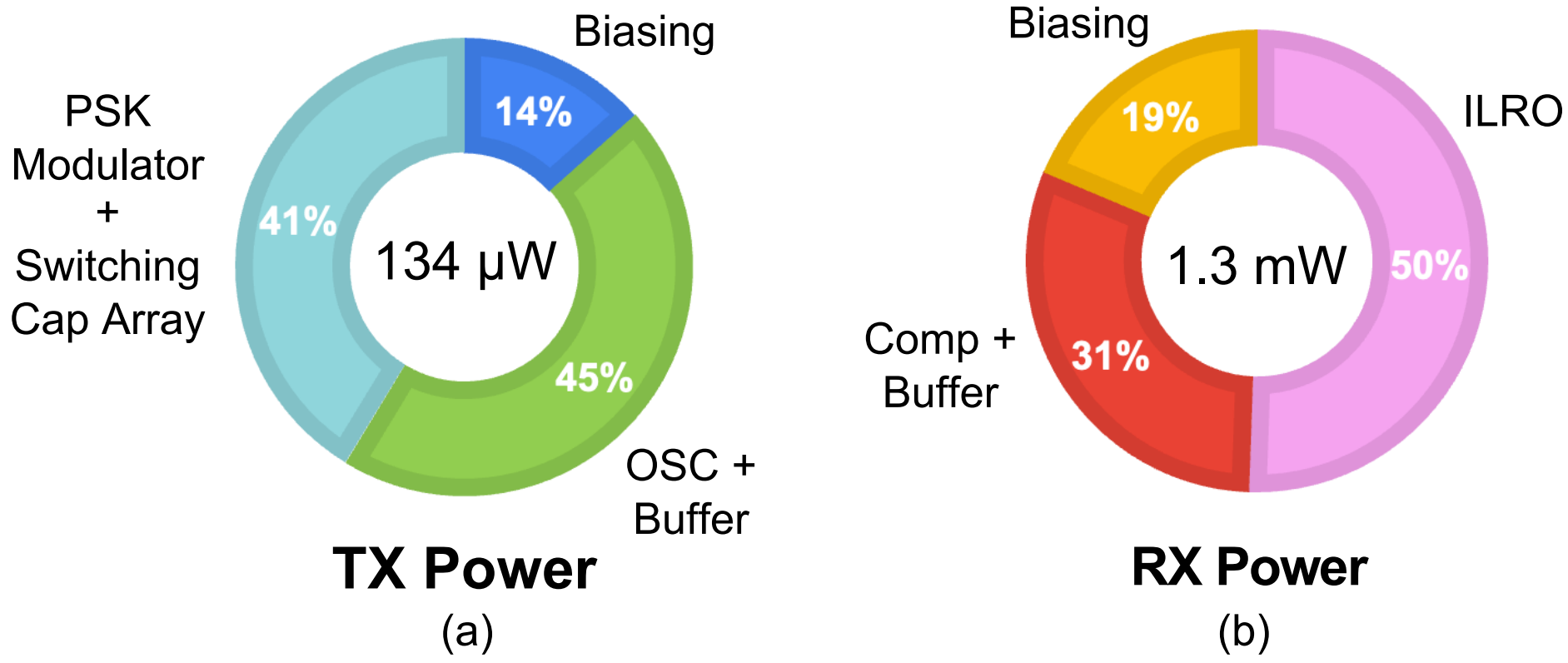} \vspace{-3mm}
    \caption{Breakdown of the measured power consumption of the (a) TX and (b) RX modules.}
    \label{fig:power}
\end{figure}

Finally, Fig.~\ref{fig:power} shows the measured power breakdowns of the QPSK uplink TX and downlink FSK RX circuits, respectively. The implant-side TX and RX consume 134\,$\mu$W and 1.3\,mW when active, respectively. In a complete implant system, a PMU with an energy-storage element could buffer their peak demand, with duty cycling used to keep average consumption within the target load power, as discussed in Section~III-A.

Table~II summarizes the key performance metrics of the proposed frequency-splitting-based implant-side IC and compares them with state-of-the-art wireless WPT and data communication link designs. By exploiting the alignment between the uplink backscatter TF and the forward-link WPT eigenmodes, the measured backscatter uplink achieves a state-of-the-art uplink data rate of 200\,Mb/s with an implant-side TX energy consumption of 0.67\,pJ/b, offering lower implant-side TX energy per bit than the prior 200\,Mb/s inductive-link design~\cite{WPTRabeay} at the same data rate. In addition, the proposed dual-eigenmode FSK architecture supports a 60\,Mb/s downlink at 21.7\,pJ/b, significantly improving upon prior near-field FSK implementations through the enlarged eigenmode frequency separation enabled by frequency splitting. Furthermore, this dual-eigenmode architecture maintains a robust simultaneous PTE of 48.6\%, exceeding the PTEs reported by recent RF-based~\cite{WPTmutiple,10145102} and ME-based~\cite{10714003,10693647} wireless implant systems.

\begin{table*}[!ht]
\centering
\caption{Comparison with State-of-the-Art Designs}\label{table:wpt}
\scriptsize
\setlength{\tabcolsep}{1pt}
\renewcommand{\arraystretch}{1.3}
\resizebox{1\textwidth}{!}{
\begin{tabular}{|
>{\centering\arraybackslash}m{2.4cm}|
>{\centering\arraybackslash}m{1.6cm}|
>{\centering\arraybackslash}m{1.6cm}|
>{\centering\arraybackslash}m{1.6cm}|
>{\centering\arraybackslash}m{1.6cm}|
>{\centering\arraybackslash}m{1.6cm}|
>{\centering\arraybackslash}m{1.6cm}|
>{\centering\arraybackslash}m{1.6cm}|
>{\centering\arraybackslash}m{1.6cm}|}
\hline
 & \textbf{This Work} & \makecell{TBioCAS 2024 \\\cite{10693647}} & \makecell{ISSCC 2023 \\\cite{WPTmutiple}} & \makecell{JSSC 2023\\ \cite{10145102}} & \makecell{ISSCC 2018\\ \cite{WPTRabeay}} & \makecell{ISSCC 2021\\ \cite{9365781}} & \makecell{JSSC 2025\\ \cite{11229985}} & \makecell{JSSC 2025\\ \cite{10897927}} \\
\hline
Technology & 65~nm & 180~nm & 65~nm & 65~nm & 65~nm & 180~nm & 180~nm & 180~nm \\
\hline
Distance (mm) & 6.6 (porcine) & 20 (porcine) & 4.2 (air) & 21 (porcine) + 9 (air) & 11 (porcine) & 5 (porcine) & 5 (porcine) & 6 (air) \\
\hline
\multicolumn{9}{|c|}{\textbf{WPT Power}} \\
\hline
WPT Method & \makecell{Inductive\\coupling} & \makecell{Magneto-\\electric} & RF & RF & N/A & \makecell{Inductive\\coupling} & \makecell{Inductive\\coupling} & \makecell{Inductive\\coupling} \\
\hline
WPT Freq. (MHz) & 510 & 0.331 & 403.2 & 408 & N/A & 7.5 & 6.8 / 7.2 & 6.78 \\
\hline
Efficiency (\%) & 48.6 (AC-DC) & 0.37 \textsuperscript{a} & 2.5 (AC-AC) & 0.416 (AC-AC) & N/A & 56.7 (DC-DC) & 60.2 \textsuperscript{a} & 48.6 (DC-DC) \\
\hline
\multicolumn{9}{|c|}{\textbf{Data Uplink}} \\
\hline
Link Type & Backscattering & Backscattering & Backscattering & RF \textsuperscript{b} & \makecell{Inductive\\coupling} & N/A & N/A & N/A \\
\hline
Data Freq. (MHz) & 390 & 0.331 & 403.2--504 & 1118 & 200 & N/A & N/A & N/A \\
\hline
Data Rate (Mb/s) & \textbf{200} & 0.017 & 20.16 & 0.25 & 200 & N/A & N/A & N/A \\
\hline
BER & \textless{}10\textsuperscript{-5} & \textless{}3\texttimes{}10\textsuperscript{-6} (2cm) & \textless{}1.2\texttimes{}10\textsuperscript{-7} & \textless{}8\texttimes{}10\textsuperscript{-4} & \textless{}5\texttimes{}10\textsuperscript{-11} & N/A & N/A & N/A \\
\hline
TX Energy/bit (pJ/b) & \textbf{0.67} & 0.9 & 0.8 & 140 & 1.5 & N/A & N/A & N/A \\
\hline
\multicolumn{9}{|c|}{\textbf{Data Downlink}} \\
\hline
Link Type & Near-field FSK & N/A & N/A & N/A & N/A & Near-field FSK & Near-field FSK & Harmonic communication \\
\hline
Data Rate (Mb/s) & \textbf{60} & N/A & N/A & N/A & N/A & 2.5 & 1 & 4 \\
\hline
BER & \textless{}10\textsuperscript{-5} & N/A & N/A & N/A & N/A & \textless{}4\texttimes{}10\textsuperscript{-7} & \textless{}10\textsuperscript{-7} & \textless{}10\textsuperscript{-9} \\
\hline
RX Energy/bit (pJ/b) & \textbf{21.7} & N/A & N/A & N/A & N/A & 96 & 196 & N/A \textsuperscript{c} \\
\hline
\end{tabular}
}
\vspace{2mm}
\begin{minipage}{\linewidth}
\footnotesize
\textsuperscript{a} Efficiency calculation method not specified.
\textsuperscript{b} Shares the same pair of coils as the WPT link.
\textsuperscript{c} Demodulation implemented off-chip.
\end{minipage}
\end{table*}
\section{Conclusion}

This paper presented an implant-side IC implementing a dual-eigenmode WPT and bidirectional data communication architecture that exploits frequency-splitting in strongly coupled inductive links to alleviate the conventional trade-off between WPT efficiency and communication bandwidth. A key theoretical finding of this work is that the reverse uplink backscatter TF  exhibits dual-eigenmode characteristics closely aligned with the forward WPT eigenmodes. Leveraging this property, the proposed architecture allocates the upper resonant eigenmode for efficient power delivery while aligning the backscatter uplink with the lower eigenmode to maximize the reverse-link transmission gain. In addition, the large eigenmode frequency separation naturally enables a robust high-speed FSK downlink.

Implemented in a 65\,nm CMOS process and validated \textit{ex vivo} through 6.6\,mm of porcine tissue, the developed system experimentally validates the theoretical analysis and achieves state-of-the-art performance in bidirectional communication and WPT. The prototype achieves a 200\,Mb/s QPSK backscatter uplink at 0.67\,pJ/b and a 60\,Mb/s FSK downlink at 21.7\,pJ/b, while simultaneously maintaining a peak AC–DC PTE of 48.6\% over a 450\,MHz inductive link.

This work establishes a scalable framework for simultaneously enabling WPT and high-speed bidirectional communication in strongly coupled inductive links. The proposed architecture provides an effective foundation for next-generation battery-free neural implants capable of supporting high-resolution neural recording from large channel-count arrays. The framework can be naturally extended to different coil geometries and implant form factors, provided that the coupling coefficient remains above the splitting threshold. Reducing the RX coil size at a fixed separation generally lowers coupling, making the splitting condition harder to satisfy. Increasing the load resistance $R_L$ lowers the splitting threshold, helping accommodate larger coil separations or smaller RX coils. However, increasing $R_L$ reduces the delivered power at a given load voltage. These design adjustments may enable operation through thicker tissue, provided that sufficient coupling and power transfer are maintained. For applications requiring higher load power, operating voltage, load impedance, and coil geometry offer design trade-offs among power delivery, coupling margin, and implant area. Raising $f_0$ can broaden the modulation bandwidth, but also raises the splitting threshold at fixed $L_2$ and $R_L$ in the load-dominated regime and may increase tissue losses. Future work may combine primary-side reflection sensing with downlink-controlled tuning to maintain eigenmode alignment under varying physiological conditions. Reallocating the eigenmode frequencies to comply with spectrum regulations is another direction toward practical applications.

\bibliographystyle{IEEEtran}
\bibliography{ref}

\ifCLASSOPTIONcaptionsoff
  \newpage
\fi

\begin{IEEEbiography}[{\includegraphics[width=1in,height=1.25in,keepaspectratio]{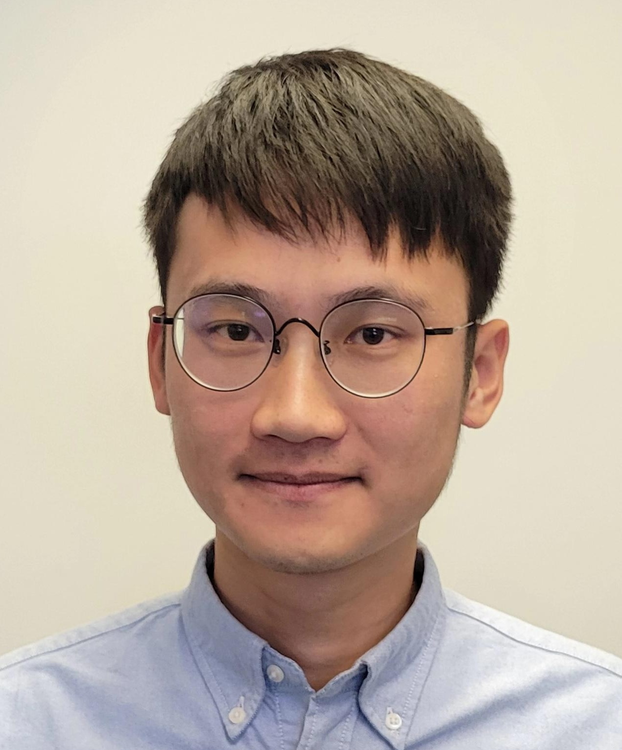}}]{Yu Huang}~(Graduate Student Member, IEEE) received the B.Sc. degree from Dalian University of Technology, China, in 2019, and the M.Sc. degree (\textit{cum laude}) from Delft University of Technology in the Netherlands in 2021, both in electrical engineering. From 2020 to 2021, he was a research student with imec Eindhoven, The Netherlands. Currently he is pursuing the Ph.D. degree with the University of Toronto, Canada, with a research focus on low-power ICs for biomedical applications.
\end{IEEEbiography}

\begin{IEEEbiography}[{\includegraphics[width=1in,height=1.25in,keepaspectratio]{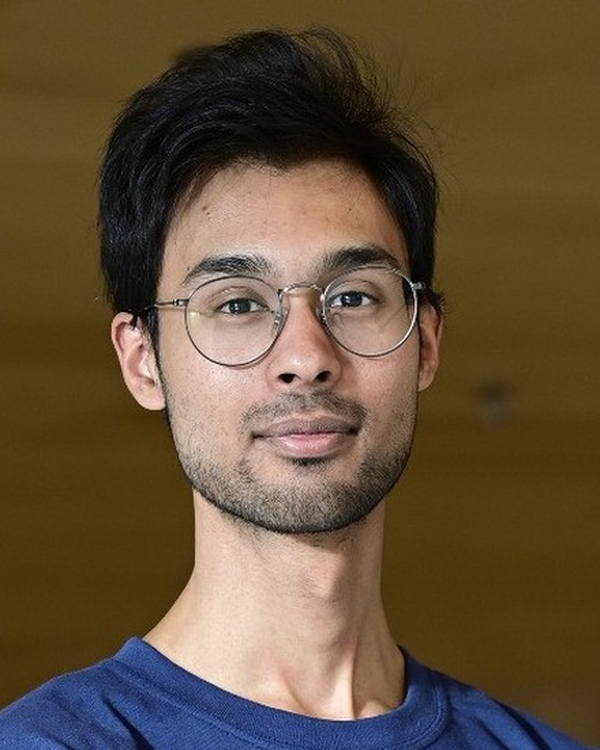}}]{Swarnava Ghosh}is pursuing a Bachelor of Applied Science in Electrical Engineering at the University of Toronto. Throughout his time in his undergraduate studies, Swarnava has had a core focus on wireless communications. He is the design lead of the RF and Ground Station segments for the Space Systems division at the University of Toronto Aerospace Team (UTAT) where he is directing both electromagnetics and signal processing initiatives. In addition, Swarnava has aided in design and testing of communication systems as part of his summer research at the X-Lab. Currently, Swarnava has opted to take a work term as a design verification intern at Qualcomm with the Low Power Audio and AI team, after which he will return to finishing his undergraduate studies.
\end{IEEEbiography}

\begin{IEEEbiography}[{\includegraphics[width=1in,height=1.25in,keepaspectratio]{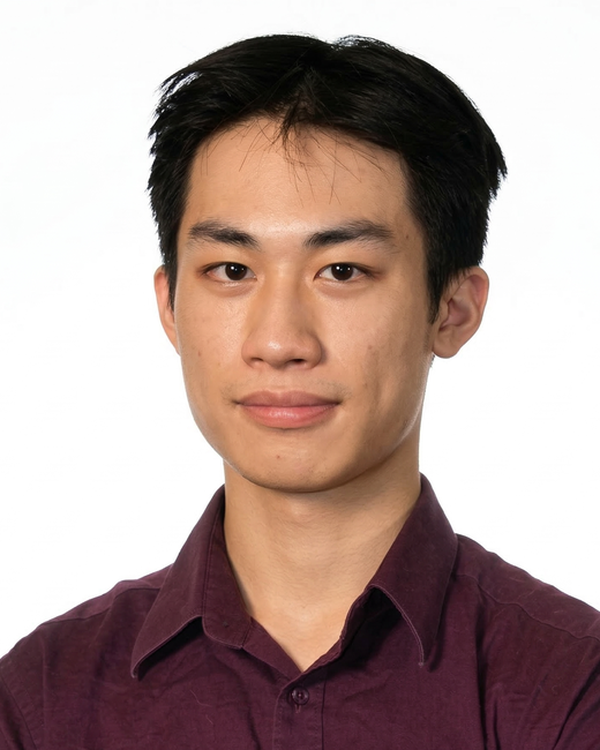}}]{Eric Liu}~(Student Member, IEEE) is currentlypursuing the B.Sc. degree with the Department of Electrical and Computer Engineering at the University of Toronto, Toronto, ON, Canada. As part of his Professional Experience Year (PEY), he is serving as an IC Layout Engineer, specializing in high-speed SerDes design using FinFET technology. His research interests include analog circuits, electro-optics, RF systems, and the development of new design methodologies for integrated systems.
\end{IEEEbiography}

\begin{IEEEbiography}[{\includegraphics[width=1in,height=1.25in,keepaspectratio]{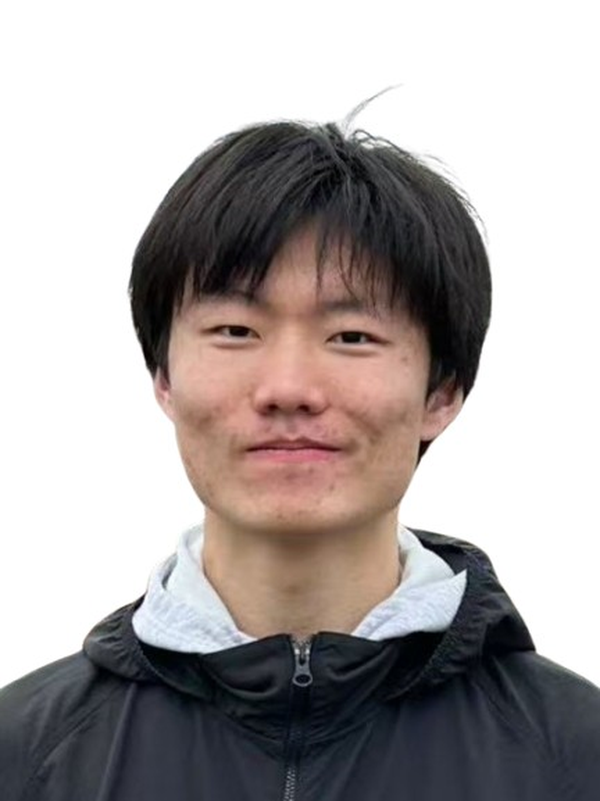}}]{Yongkang Cheng}
is currently pursuing the BASc degree in Computer Engineering at the University of Toronto, Toronto, ON, Canada. He is an undergraduate researcher in the X-Lab.

His research interests include machine learning, embedded systems, brain--machine interfaces, digital signal processing, and FPGA-based acceleration for edge devices.
\end{IEEEbiography}

\begin{IEEEbiography}[{\includegraphics[width=1in,height=1.25in,keepaspectratio]{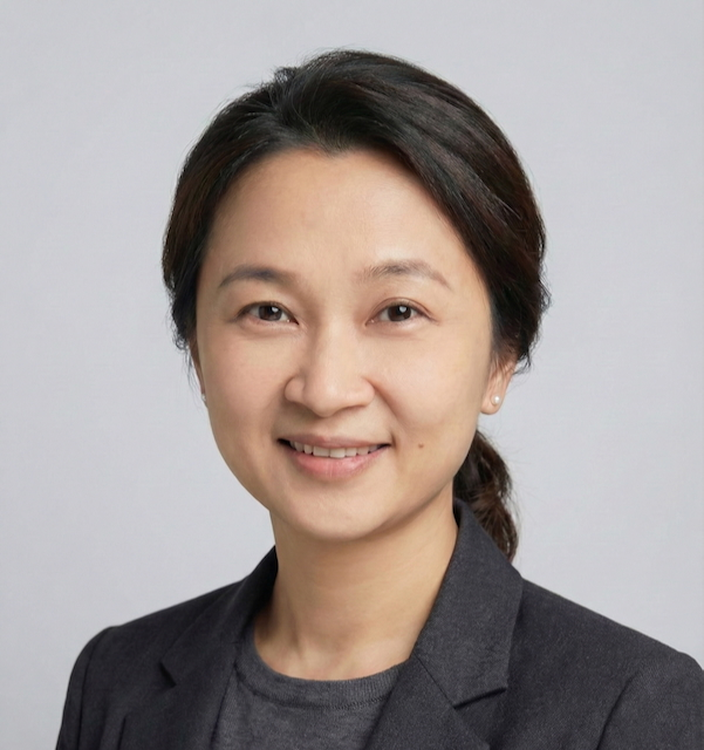}}]{Ping-Hsuan Hsieh}~(Member, IEEE) received the Ph.D. degree in electrical engineering from the University of California, Los Angeles, Los Angeles, CA, USA, in 2009. She was with the IBM Thomas J. Watson Research Center, Yorktown Heights, NY, USA, from 2009 to 2011. She joined the Electrical Engineering Department, National Tsing Hua University, Hsinchu, Taiwan, in 2011, where she is currently a Full Professor. Her research interests include mixed-signal IC designs for high-speed electrical data communications, clocking and synchronization systems, and energy-harvesting systems. She is a TPC Member of ISSCC, CICC, and A-SSCC. She served as an Associate Editor for \textsc{IEEE Transactions on Circuits and Systems---I: Regular Papers}, \textsc{IEEE Open Journal of Circuits and Systems}, and \textsc{IEEE Solid-State Circuits Letters}, and as a Guest Editor for \textsc{IEEE Journal of Solid-State Circuits}. She is a SSCS AdCom Member-at-Large. From 2023 to 2024, she was an IEEE SSCS Distinguished Lecturer.
\end{IEEEbiography}

\begin{IEEEbiography}[{\includegraphics[width=1in,height=1.25in,keepaspectratio]{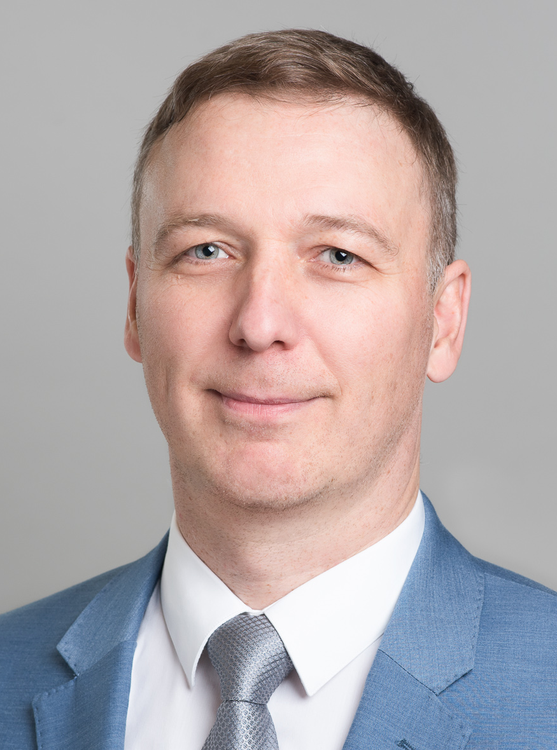}}]{Roman Genov}~(S’96–M’02–SM’11) received the B.S. degree in Electrical Engineering from Rochester Institute of Technology, NY in 1996 and the M.S.E. and Ph.D. degrees in Electrical and Computer Engineering from Johns Hopkins University, Baltimore, MD in 1998 and 2003 respectively.

He is currently a Professor in the Department of Electrical and Computer Engineering at the University of Toronto, Canada, where he is a member of Electronics Group and Biomedical Engineering Group and the Director of Intelligent Sensory Microsystems Laboratory. Dr. Genov’s research interests are primarily in analog and digital integrated circuits and systems for energy-constrained biomedical and consumer sensory applications, such as implantable neural interfaces and computational image sensors.

Dr. Genov is a co-recipient of Jack Kilby Award for Outstanding Student Paper at IEEE International Solid-State Circuits Conference, Best Paper Award of \textsc{IEEE Transactions on Biomedical Circuits and Systems}, Best Paper Award of IEEE Biomedical Circuits and Systems Conference, Best Student Paper Award of IEEE International Symposium on Circuits and Systems, Best Paper Award of IEEE Circuits and Systems Society Sensory Systems Technical Committee, Best Paper Award of IEEE Circuits and Systems Society Biomedical Circuits and Systems Technical Committee, GlobalFoundries Micro-Nanosystems Design Award, Award for Excellence in Microsystems Design Methodology, Brian L. Barge Award for Excellence in Microsystems Integration, MEMSCAP Microsystems Design Award, DALSA Corporation Award for Excellence in Microsystems Innovation, and Canadian Institutes of Health Research Next Generation Award. He was a Technical Program Co-chair at IEEE Biomedical Circuits and Systems Conference, a member of IEEE International Solid-State Circuits Conference International Program Committee, and a member of IEEE European Solid-State Circuits Conference Technical Program Committee. He was also an Associate Editor of \textsc{IEEE Transactions on Biomedical Circuits and Systems}, \textsc{IEEE Transactions on Circuits and Systems-II: Express Briefs} and \textsc{IEEE Signal Processing Letters}, as well as a Guest Editor for \textsc{IEEE Journal of Solid-State Circuits}.
\end{IEEEbiography}

\begin{IEEEbiography}[{\includegraphics[width=1in,height=1.25in,keepaspectratio]{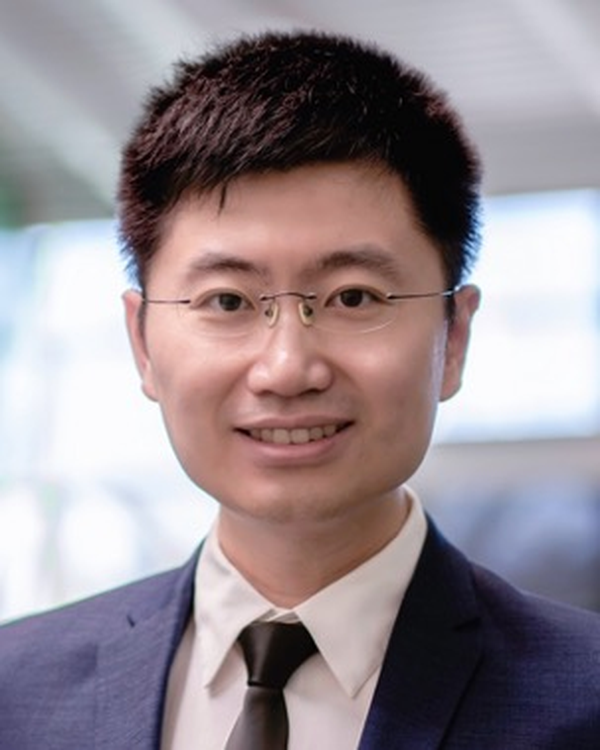}}]{Xilin Liu}~(Senior Member, IEEE) obtained his Ph.D. degree from the University of Pennsylvania, Philadelphia, PA, USA, in 2017. He is currently an Assistant Professor in the Edward S. Rogers Sr. Department of Electrical and Computer Engineering (ECE) at the University of Toronto, Toronto, ON, Canada. He is also an affiliated scientist at the University Health Network (UHN), Toronto, ON, Canada. Before joining the University of Toronto, he held industrial positions at Qualcomm Inc., San Diego, CA, USA.

Dr. Liu's research interests include analog and mixed-signal IC design for emerging applications, including bioelectronics, edge AI, and digital communications. He was a co-recipient of the IEEE Biomedical Circuits and Systems Conference (BioCAS) Best Paper Award (first place) in 2015. He received the IEEE Solid-State Circuits Society (SSCS) Predoctoral Achievement Award in 2016 and the IEEE International Symposium on Circuits and Systems (ISCAS) Best Student Paper Award (second place) in 2017. He was also a co-recipient of the IEEE SSCS-Brain Best Paper Award in 2024.

Dr. Liu served as an Associate Editor of the \textsc{IEEE Transactions on Biomedical Circuits and Systems} (TBioCAS) and the \textsc{IEEE Transactions on Circuits and Systems II: Express Briefs} (TCAS-II). He served as Local Co-Chair of BioCAS in 2023, Tutorial Co-Chair of BioCAS in 2024, and Demo Co-Chair of both ISCAS and BioCAS in 2026. He also served as Session Co-Chair of the Student Research Preview at the IEEE International Solid-State Circuits Conference (ISSCC) in 2024 and 2025.
\end{IEEEbiography}

\end{document}